\documentclass{aastex701}
\usepackage{graphicx}
\usepackage{subcaption}
\usepackage{bm}

\DeclareRobustCommand{\rev}[1]{#1}
\DeclareRobustCommand{\mrev}[1]{#1}

\begin{document}

\title{Anisotropic Fragmentation in OMC-1: A Tidal Origin of Converging Filamentary Networks}

\author[orcid=0009-0004-6171-0388,gname=Yifei, sname=Ding]{Yifei Ding} 
\affiliation{South-Western Institute for Astronomy Research, Yunnan University, Chenggong District, Kunming 650091, P. R. China}
\email{yfding@stu.ynu.edu.cn}

\author[orcid=0000-0003-3144-1952, gname=Guang-Xing, sname=Li]{Guang-Xing Li}
\affiliation{South-Western Institute for Astronomy Research, Yunnan University, Chenggong District, Kunming 650091, P. R. China}
\email[show]{ligx.ngc7293@gmail.com}

\author[orcid=0000-0003-0596-6608,gname=Mengke, sname=Zhao]{Mengke Zhao} 
\affiliation{School of Astronomy and Space Science, Nanjing University, 163 Xianlin Avenue, Nanjing 210023, Jiangsu, People's Republic of China}
\affiliation{Key Laboratory of Modern Astronomy and Astrophysics (Nanjing University), Ministry of Education, Nanjing 210023, Jiangsu, People's Republic of China}
\email{mkzhao628@gmail.com}

\correspondingauthor{Guang-Xing Li} 

\begin{abstract}
Hub-filament systems are ubiquitous in massive star-forming regions. To evaluate the effect of tidal forces on gas fragmentation in OMC-1, we reconstruct its 3D density structure, derive the tidal tensor ($T_{ij}$), and compare the classical and tidally modified Jeans scales. We find that the tidal environment is highly anisotropic: only a minor fraction of the region ($\sim 5.7\%$ of the pixels, containing $\sim 43.1\%$ of the slice mass) undergoes full compression in all directions, while most remaining pixels experience transverse compression and longitudinal extension. This anisotropy suppresses spherical collapse and favors filamentary fragmentation, which is predominant under extensive tides. We identify a transition toward strong tidal regulation at a characteristic classical Jeans length of $\lesssim 0.26$\,pc (limited by the spatial resolution). \rev{In regions with classical Jeans lengths smaller than $0.26$\,pc, local self-gravity dominates, whereas as the classical Jeans length increases toward this value, the extensive effect of the tides has a greater impact on the geometry of the fragmentation.} Despite the transition in dynamical regulation, the tidally modified Jeans mass increases by a factor of less than $3$ even in the most extensive regions. Thus, tides can fundamentally alter the geometry of collapse while only moderately changing the characteristic fragmentation mass. This demonstrates that tides can be a primary driver of filamentary networks in molecular clouds. Under tidal regulation, filaments transport gas from the envelope to the central cores, accumulating the mass essential for star formation.
\end{abstract}


\section{Introduction} \label{sec:intro}
Filaments are common in molecular clouds and regulate the early stages of star formation \citep{Schneider1979, Myers2009}. Observations from the \textit{Herschel Space Observatory} have established these filaments as the primary reservoirs of dense gas, channeling gas into pre-stellar cores \citep{Andre2010, Molinari2010}. These filaments typically exhibit characteristic widths of $\sim 0.1$\,pc \citep{Arzoumanian2011, Arzoumanian2019}. Nested within them are velocity-coherent sub-structures, or ``fibers'', which have been identified as the fundamental building blocks of the broader filamentary network \citep{Hacar2013, Hacar2018}. 

Within hub-filament systems \citep{Myers2009,Kumar2020}, the stability of these filamentary structures is classically assessed using the critical line mass (mass per unit length, $M_{\text{line,crit}} \approx 2 c_s^2 /G $) for an unmagnetized isothermal cylinder \citep{Ostriker1964, Inutsuka1992}. Filaments with a line mass exceeding this threshold are considered gravitationally supercritical and prone to radial collapse and fragmentation into dense cores \citep{Andre2010, Andre2014}. Correspondingly, the characteristic width of internal fibers is frequently compared to the local Jeans scale to evaluate their formation \citep{Arzoumanian2011}. However, both the critical line mass criterion and the classical Jeans theory \citep{Jeans1902} are based on idealized geometries or assume isotropic collapse, failing to account for the anisotropic gravitational deformation present in these environments. To address this, \citet{Jog2013} introduced external tidal fields into the stability analysis, demonstrating how tidal deformation alters the instability criterion. Building on this, \citet{li2024modificationjeanscriterionexternal} generalized the framework to three dimensions using the tidal tensor ($T_{ij}$). These studies provide the theoretical basis for examining how a non-uniform gravitational environment modifies local gravitational instability. Despite these advancements, it remains unclear how these anisotropic forces regulate the fragmentation, and whether they primarily modify the characteristic fragmentation scale or the geometry of collapse.

Theoretically, depending on the local tidal tensor, gas can be driven into three distinct fragmentation modes: fully compressive cores, filamentary networks, or sheet-like structures \citep{Hahn2007,Forgan2016}. However, observations predominantly reveal hub-filament architectures \citep{Myers2009, Andre2010}; see also ALMA observations by \citet{Kainulainen2017,Hacar2018}. While extensive tides can in principle drive both filamentary and sheet-like fragmentation \citep{Hahn2007}, configurations with two comparable compressive directions naturally favor filamentary collapse, whereas sheet-like fragmentation requires a more restrictive tidal geometry. Consequently, tidal forces may offer a natural physical explanation for why hub-filament systems are ubiquitous while sheet-like structures are rarely observed. While other mechanisms, such as supersonic turbulence \citep{MacLow2004} and magnetic fields \citep{soler}, are also widely discussed as drivers of hierarchical filamentary structures, this study intentionally isolates the tidal framework to test whether gravitational tidal deformation alone can naturally reproduce the observed morphologies at these scales. 

As the nearest massive star-forming region, the Orion Molecular Cloud 1 (OMC-1) serves as an ideal laboratory for testing the tidal framework \citep{Genzel1989, Bally2008}. High-resolution observations in this region have resolved the filamentary network into bundles of finer fibers with a characteristic width of $\sim 0.035$\,pc (FWHM) \citep{Hacar2018}. In this work, we investigate the role of tidal gravity in shaping the fiber and filament network in OMC-1 by reconstructing the 3D density structure from \textit{Herschel} data and cross-comparing the derived tidal field with the ALMA+IRAM N$_2$H$^+$ observations.

The article is structured as follows: Section \ref{sec:theory} establishes the theoretical background, and Section \ref{sec:data_method} presents the observational data. Section \ref{sec:analysis} details the 3D reconstruction methodology and the ACA method used to evaluate the Jeans length. The results of the tidal analysis are reported in Section \ref{sec:results}. Finally, Section \ref{sec:conclusion} provides a summary of our conclusions and discussion.

\section{Tidal Forces in Star-Forming Regions} \label{sec:theory}

\begin{figure*}[t!]
    \centering
    \begin{subfigure}[b]{0.32\textwidth}
        \centering
        \includegraphics[width=\textwidth]{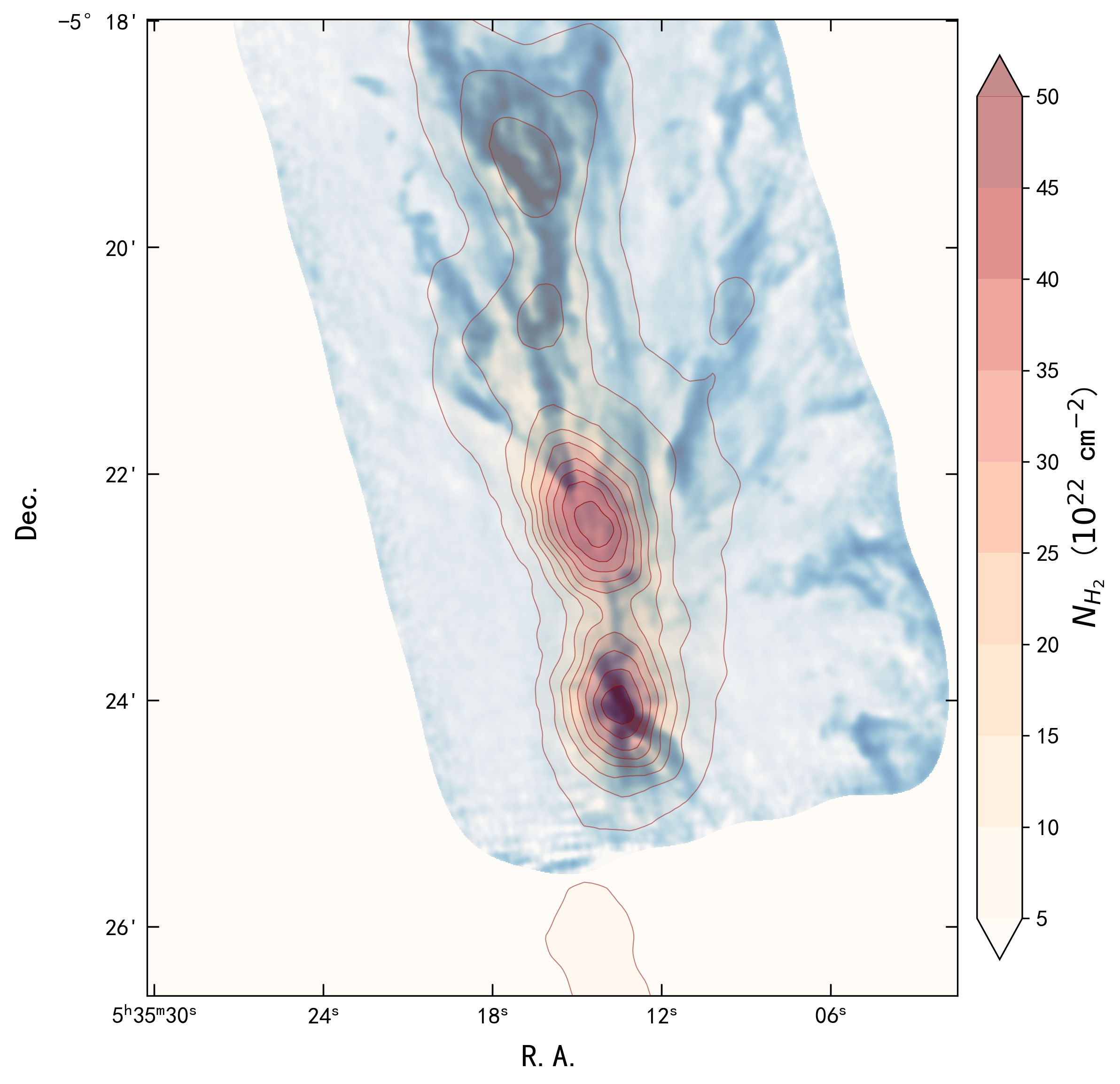}
        \caption{H$_2$ contours on N$_2$H$^+$} 
        \label{fig:hacar_contour}
    \end{subfigure}
    \hfill 
    \begin{subfigure}[b]{0.32\textwidth}
        \centering
        \includegraphics[width=\textwidth]{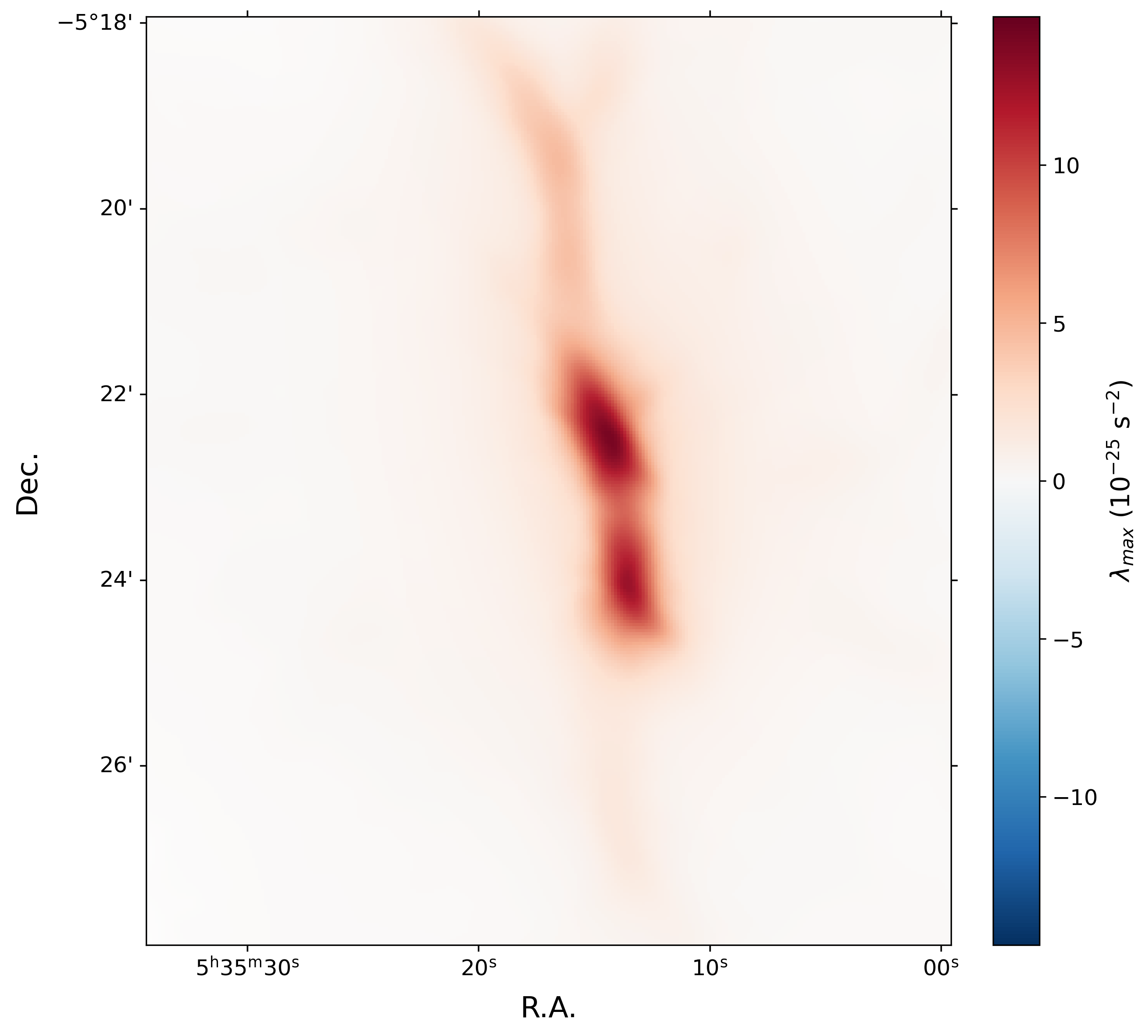}
        \caption{$\lambda_{\max}$ distribution}
        \label{fig:lmax}
    \end{subfigure}
    \hfill 
    \begin{subfigure}[b]{0.32\textwidth}
        \centering
        \includegraphics[width=\textwidth]{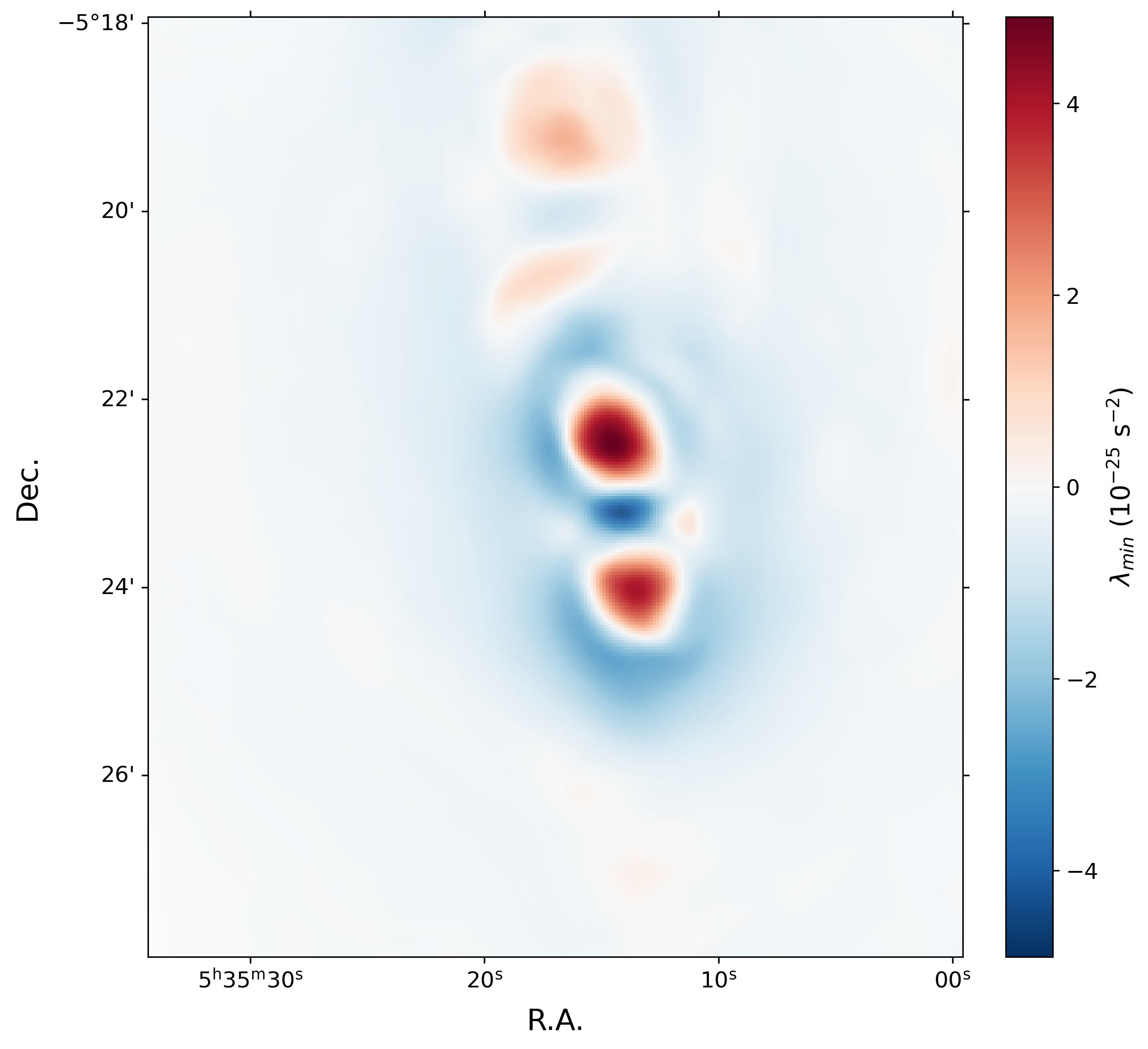}
        \caption{$\lambda_{\min}$ distribution}
        \label{fig:lmin}
    \end{subfigure}
    \caption{\textbf{Gas morphology and tidal tensor eigenvalues in OMC-1.} 
    \textbf{(a)} Comparison of large-scale $H_2$ column density (contours) with the fiber network (background). The background shows the N$_2$H$^+$ integrated intensity from \citep{Hacar2018}, while the \textit{Herschel} contours outline the global mass distribution.
    \textbf{(b)} Map of the maximum tidal eigenvalue ($\lambda_{\max}$). High positive values trace the main axis of the filament system, indicating strong transverse compression.
    \textbf{(c)} Map of the minimum tidal eigenvalue ($\lambda_{\min}$). The discrete peaks mark regions where the tidal field becomes fully compressive ($\lambda_{\min} > 0$), spatially coinciding with localized dense cores. Both panels b$)$ and c$)$ are extracted directly from the central slice of the eigenvalue cubes.}
    \label{fig:overview}
\end{figure*}

\citet{Jog2013} derived the dispersion relation for a fluid in \rev{an external} tidal field. \rev{Adopting the three-dimensional tensor formulation} of \citet{li2024modificationjeanscriterionexternal}, we express the dispersion relation as:

\begin{equation}
\label{eq:dispersion}
\omega^2 = c_s^2 k^2 - 4\pi G\rho - \mrev{\tilde{\lambda}_i},
\end{equation}

where \rev{$c_s$ is the isothermal sound speed and $\tilde{\lambda}_i$ denotes} the eigenvalue of the external \rev{(anisotropic)} tidal tensor along the perturbation wave vector. \rev{In this formulation, a positive $\tilde{\lambda}_i$ acts in concert with local self-gravity ($4\pi G\rho$) to promote gravitational instability, whereas a negative $\tilde{\lambda}_i$ counteracts self-gravity.}

\rev{To relate $\tilde{\lambda}_i$ to the global gravitational potential $\Phi$, we first define the full gravitational tidal tensor (Hessian) as}

\begin{equation}
T_{ij}=\frac{\partial^2\Phi}{\partial x_i\partial x_j},
\end{equation}

\rev{whose trace satisfies ${\rm Tr}(T)=4\pi G\rho$ via the Poisson equation, capturing the isotropic local self-gravity.} In our analysis, the external tidal contribution is \rev{isolated by taking the trace-free (anisotropic) part of $T_{ij}$,}

\begin{equation}
\mrev{\tilde{T}_{ij}}=T_{ij}-\frac{1}{3}{\rm Tr}(T)\delta_{ij}=T_{ij}-\frac{4\pi G\rho}{3}\delta_{ij}.
\end{equation}

\rev{Letting $\lambda_{\min} \le \lambda_{\mathrm{mid}} \le \lambda_{\max}$ denote the ordered eigenvalues of the full tidal tensor $T_{ij}$, subtracting the isotropic self-gravity term leaves the principal axes unchanged while shifting each eigenvalue according to}

\begin{equation}
\mrev{\tilde{\lambda}_i}=\lambda_i-\frac{4\pi G\rho}{3},
\end{equation}

\rev{which yields the corresponding ordered eigenvalues $\tilde{\lambda}_{\min} \le \tilde{\lambda}_{\mathrm{mid}} \le \tilde{\lambda}_{\max}$ of $\tilde{T}_{ij}$.} Throughout this work, $\lambda_i$ \rev{($\lambda_{\min}, \lambda_{\mathrm{mid}}, \lambda_{\max}$)} denotes the eigenvalues of the full tidal tensor and is used to characterize the tidal geometry, whereas \rev{$\tilde{\lambda}_i$ ($\tilde{\lambda}_{\min}, \tilde{\lambda}_{\mathrm{mid}}, \tilde{\lambda}_{\max}$)} denotes the eigenvalues of the trace-free external component and is used in the modified Jeans analysis.

\rev{Setting $\omega^2 = 0$ in Equation~(\ref{eq:dispersion}), we obtain the direction-dependent modified Jeans length in the presence of tides:}

\begin{equation}
\label{eq:LJ_mod}
\mrev{L_{J,i} = L_J \left( 1 + \frac{\tilde{\lambda}_i}{4\pi G\rho} \right)^{-1/2},}
\end{equation}

\rev{where $L_J = c_s \sqrt{\pi / (G\rho)}$ is the classical isotropic Jeans length. This formalism allows us to quantify how anisotropic tidal forces modify both the geometry and characteristic scales of fragmentation.} We identify two characteristic scales governed by the extreme eigenvalues of the anisotropic tidal tensor, which together characterize the directional modification of gravitational instability:

\textbf{1. The Maximum Compressive Jeans Scale ($L_{J,\mathrm{comp}}$)}, governed by \rev{the maximum anisotropic tidal eigenvalue ($\tilde{\lambda}_{\max}$)}:

\begin{equation}
L_{J,\mathrm{comp}} =L_J\left(1+\frac{\mrev{\tilde{\lambda}_{\max}}}{4\pi G\rho}\right)^{-1/2}.
\end{equation}

\rev{Because ${\rm Tr}(\tilde{T}) = \sum \tilde{\lambda}_i = 0$, $\tilde{\lambda}_{\max}$ is strictly positive in any non-vanishing anisotropic field. Consequently,} $L_{J,\mathrm{comp}}$ is smaller than $L_J$, representing the direction along which the external tidal field assists local self-gravity and promotes fragmentation at smaller scales.

\par

\textbf{2. The Extensive Jeans Scale ($L_{J,\mathrm{ext}}$)}, governed by \rev{the minimum anisotropic tidal eigenvalue ($\tilde{\lambda}_{\min}$)}:

\begin{equation}
L_{J,\mathrm{ext}} =L_J \left(1+\frac{\mrev{\tilde{\lambda}_{\min}}}{4\pi G\rho}\right)^{-1/2}.
\end{equation}

The \rev{overall deformation geometry} differs depending on the sign of \rev{the minimum full eigenvalue,} $\lambda_{\min}$:

\begin{itemize}
    \item \textbf{Compressive Regime ($\lambda_{\min}>0$):} the full gravitational Hessian is compressive along all three principal directions\rev{, favoring quasi-isotropic collapse.}

    \item \textbf{Tidally Extensive Regime ($\lambda_{\min}<0$):} \rev{the full tidal field stretches the gas along at least one principal axis. Since $\tilde{\lambda}_{\min} = \lambda_{\min} - 4\pi G\rho/3 < 0$,} the external tidal field opposes local self-gravity along \rev{this} direction\rev{, enlarging $L_{J,\mathrm{ext}}$ relative to $L_J$}. If the extension is sufficiently strong ($4\pi G\rho+\mrev{\tilde{\lambda}_{\min}}\leq0$), no finite Jeans-unstable scale exists along this direction within the local stability criterion.
\end{itemize}

\subsection{Data}\label{sec:data_method}
To investigate the interplay between gravitational tidal deformation and fiber structure, we employ a complementary approach utilizing both dust continuum and molecular line observations. 

We utilize the H$_2$ column density map ($N_{H_2}$) and dust temperature map from the \textit{Herschel} Gould Belt Survey (HGBS) archive \citep{Andre2010}. The column density map is employed to reconstruct the global gravitational potential and derive the tidal tensor, while the temperature map provides the local thermal information necessary to calculate the isothermal sound speed ($c_s$). The density map is derived via SED fitting to the multi-wavelength dust continuum observations \citep{Roy2013}, which separates the column density from temperature effects. The specific derived column density and temperature maps analyzed in this work are made publicly available via ScienceDB (DOI: 10.57760/sciencedb.35948). The final map has an effective angular resolution of $36.3\arcsec$ (FWHM), limited by the diffraction limit of the longest wavelength band. This corresponds to a physical scale of $\sim 0.07$\,pc at the distance of Orion A ($d \approx 414$\,pc, \citealt{Menten2007}). While this resolution does not capture the internal substructure of individual fibers, the \textit{Herschel} map is essential for tracing the bulk of the cloud mass, allowing the large-scale gravitational potential and tidal tensor to be reconstructed without the missing-flux issues inherent to interferometric data. 

To resolve the kinematics and morphology of the dense fibers, we employ the high-resolution N$_2$H$^+$(1--0) dataset presented by \citet{Hacar2018}. These data are publicly available through the Orion 4D Project website\footnote{\url{https://sites.google.com/site/orion4dproject/}}. This dataset combines interferometric observations from ALMA with single-dish zero-spacing data from the IRAM 30m telescope. This combination is critical as it recovers the extended flux filtered out by the interferometer while achieving a high angular resolution of $4.5\arcsec$ ($\sim 0.009$\,pc). We selected N$_2$H$^+$ as it remains in the gas phase in cold, dense environments where other species, such as CO, freeze out \citep{Bergin2007}, providing the necessary molecular tracer to isolate velocity-coherent fibers. The high spatial resolution of this dataset allowed us to directly relate the orientation of individual fibers to the eigenvectors of the local tidal tensor derived from the \textit{Herschel} data.

\subsection{Tidal Field Analysis} \label{sec:analysis}
\subsubsection{3D Density Reconstruction}
Deriving the gravitational potential and the subsequent tidal tensor requires the three-dimensional density distribution, $\rho(x,y,z)$. However, observations are limited to the projected column density, $N_{H_2}$, leaving the mass distribution along the line of sight (LOS) unconstrained. 

To reconstruct the volumetric density field, we adopt the \textbf{volume density mapper} framework \citep{li2023tidescloudscontrolstar,Li2025,Zhao2026}. This method takes the observed $N_{H_2}$ map as input and generates a three-dimensional density cube, $\rho(x,y,z)$. The reconstruction is constrained such that the integration of the volumetric density along each LOS strictly recovers the observed column density. Rather than assuming arbitrary profiles, the mass distribution along the $z$-axis is determined by a physically motivated multi-scale decomposition. This approach has been demonstrated to reproduce the sum, mean, and standard deviation of underlying 3D density fields. Furthermore, the methodology of deriving and analyzing the local tidal tensor from this reconstructed 3D density field has been established and successfully applied in \citep{li2023tidescloudscontrolstar}

The resulting density cube serves as input for our global gravitational potential calculation. The detailed implementation procedures are provided in Appendix \ref{app:reconstruction}.
In the 3D density reconstruction, no density threshold or masking is applied; all voxels with positive density values across the observed region are fully included in the gravitational potential and tidal tensor calculations. A small fraction of voxels ($\sim 2\%$ of the volume) have zero density due to numerical artifacts of the multi-scale Gaussian decomposition in low-density outer regions and carry no gravitational weight. Integrating the volumetric density cube over the entire domain yields a total cloud mass of approximately $690\,M_{\odot}$.

\subsubsection{Computing Gravitational Potential and Tidal Tensor}
To compute the gravitational potential and the tidal tensor, we first map the reconstructed density data onto a Cartesian grid. The gravitational potential is computed by solving the Poisson equation $\nabla^2 \Phi = 4\pi G\rho$. The computation is performed in Fourier space, where we first obtain the density distribution in the frequency domain, $\rho_k = \hat{f}(\rho(x,y,z))$, with $\hat{f}$ denoting the Fourier transform. The gravitational potential in Fourier space is then derived via multiplication with the Green's function, $\phi_k = - 4\pi G \rho_k k^{-2}$. The gravitational potential in real space is finally recovered through the inverse Fourier transform, $\Phi(x,y,z) = \hat{f}^{-1}(\phi_k)$. To prevent artifacts from non-periodic boundaries, the density grid is zero-padded prior to the transform. Furthermore, if we consider point sources, the contribution to the local tidal tensor decays rapidly as $r^{-3}$, in contrast to the $r^{-1}$ decay of the gravitational potential. Consequently, any residual boundary effects are dynamically negligible within the analyzed cloud interior.
Subsequently, the tidal tensor, defined as $T_{ij} = \partial^2 \Phi / \partial x_i \partial x_j$, is calculated at every location. The eigenvalues and eigenvectors of the tidal tensor are computed using the \texttt{scipy.linalg.eig} function provided in the \textsc{SciPy} package \citep{Virtanen2020}. The tidal tensor yielded three eigenvalues, which are ordered as $\lambda_{\min} < \lambda_{\mathrm{mid}} < \lambda_{\max}$. 

The sign of each eigenvalue reflects the local tidal deformation mode along its corresponding eigenvector, with positive values indicating compression and negative values indicating extension. To illustrate the resulting tidal field structure within the cloud interior, we extract the central slice along the line of sight from the calculated 3D eigenvalue volumes. We focus on the central slice because, by construction, the multi-scale LOS reconstruction (Section 2.2.1) expands each density component symmetrically about the central depth; the central slice therefore maps most directly onto the structure encoded in the original 2D column density map, providing the most direct link between our 3D tidal analysis and the observational input. Since the intermediate eigenvalue $\lambda_{\mathrm{mid}}$ remains predominantly positive across most of the domain—behaving similarly to $\lambda_{\max}$—we present the spatial distributions of $\lambda_{\max}$ and $\lambda_{\min}$ in Figures~\ref{fig:overview}(b) and (c) to capture the primary compressive and extensive tidal forces, respectively.

\subsubsection{Spatial Correlation Analysis}
To elucidate the role of environmental tides, we examine the quantitative relationship between the direction-dependent tidally modified Jeans scales ($L_{J, \mathrm{comp}}$ and $L_{J, \mathrm{ext}}$) and the classical prediction ($L_J$). A direct comparison between these quantities reveals whether tides promote or suppress gravitational instability relative to the standard self-gravity baseline.

To achieve this, we employ the Adjacent Correlation Analysis \citep[ACA;][]{Li2025b}. Unlike standard pixel-by-pixel scatter plots, where intrinsic physical relationships are often obscured by large-scale spatial confounding factors, ACA isolates the local dependency between these Jeans scales by evaluating the increments between adjacent pixels. Specifically, for two spatial variables $Y_1$ and $Y_2$ (e.g., the modified and classical Jeans lengths), ACA computes the local increments $\Delta Y_1$ and $\Delta Y_2$ between all spatially contiguous pixels. The correlation vectors derived from these local increments are then mapped onto the 2D probability density function (PDF) phase space of $Y_1$ and $Y_2$. By extracting these adjacency-induced correlations, the method explicitly reveals localized, systematic physical variations that standard global statistical metrics fail to capture, thus providing a reproducible framework for analyzing spatially continuous structures.

\section{Results and Discussion} \label{sec:results}
\subsection{Tidal Environment in OMC-1} \label{subsec:tidal}
The gravitational structure of OMC-1 is characterized by the eigenvalues of the tidal tensor derived from the reconstructed density field. We argue that the three eigenvalues play physically distinct roles: $\lambda_{\max}$ sets the characteristic tidal compression scale; $\lambda_{\min}$ determines whether the gas undergoes net collapse ($\lambda_{\min} > 0$) or expansion ($\lambda_{\min} < 0$); and $\lambda_{\mathrm{mid}}$ controls the mode of fragmentation, distinguishing filamentary ($\lambda_{\mathrm{mid}} > 0$) from sheet-like ($\lambda_{\mathrm{mid}} < 0$) collapse. 

Physically, these eigenvalues represent the spatial gradient of the gravitational acceleration along the local principal axes of the tidal field. A positive eigenvalue indicates a local differential gravitational pull that drives compression, whereas a negative eigenvalue signifies tidal stretching. Consequently, the maximum tidal eigenvalue ($\lambda_{\max}$) is positive throughout the cloud. Since the trace of the tidal tensor is $\sum\lambda_{i}=4 \pi G \rho > 0$, the tidal field exerts a compressive force along at least one axis globally (Figure \ref{fig:lmax}). In contrast, the distribution of the minimum eigenvalue ($\lambda_{\min}$) reveals two distinct regions (Figure \ref{fig:lmin}).

\begin{figure}[ht!]
\centering
\includegraphics[width=0.75\textwidth]{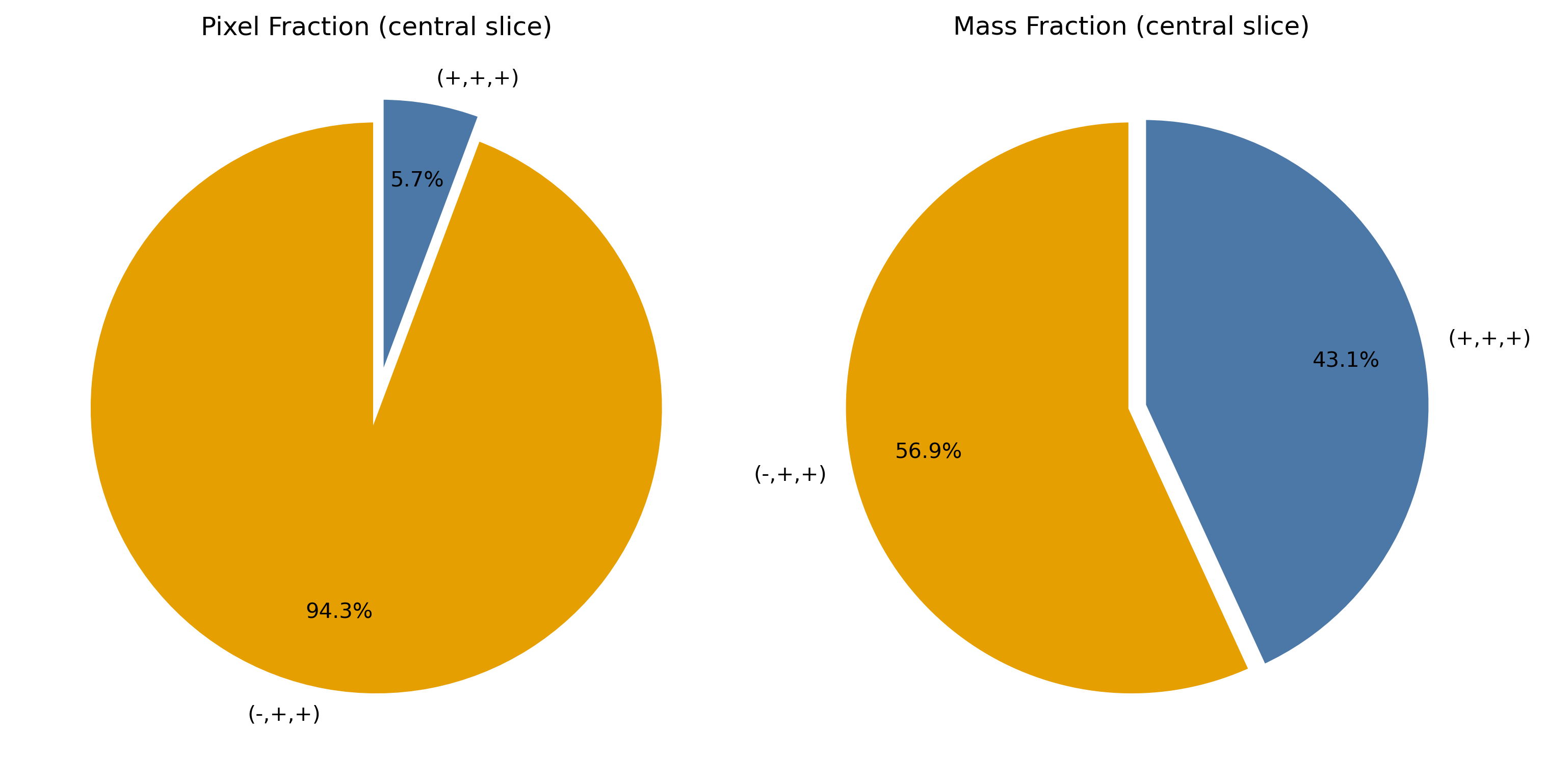}
\caption{\textbf{Fractions of the tidal deformation modes measured on the central slice:} Left: pixel fractions of the compressive $(+,+,+)$ mode and the extensive $(-,+,+)$ mode. Right: corresponding mass fractions within the same central slice.}
\label{fig:pie}
\end{figure}

We identify compact, fully compressive ``islands'' where $\lambda_{\min} > 0$, corresponding to a (+,+,+) state. These regions, which undergo quasi-isotropic collapse into cores, are highly localized, occupying only $\sim 5.7\%$ of the pixels while containing $\sim 43.1\%$ of the slice mass. The remaining $\sim 94.3\%$ of the pixels ($\sim 56.8\%$ of the slice mass) is characterized by $\lambda_{\min} < 0$ while $\lambda_{\max} > 0$, predominantly consistent with a (-,+,+) state that drives transverse compression and longitudinal extension (Figure \ref{fig:pie}). Crucially, we find that $\lambda_{\mathrm{mid}}$ and $\lambda_{\max}$ share the same sign across nearly the entire cloud. This confirms the predominantly filamentary fragmentation geometry of OMC-1. The notable absence of any significant (-,-,+) signature indicates that sheet-like structures are not a primary component of the OMC-1 hub-filament architecture, implying that gas efficiently transitions from spherical collapse to filamentary structure formation.

\begin{figure}[ht!]
\centering
\includegraphics[width=0.48\textwidth]{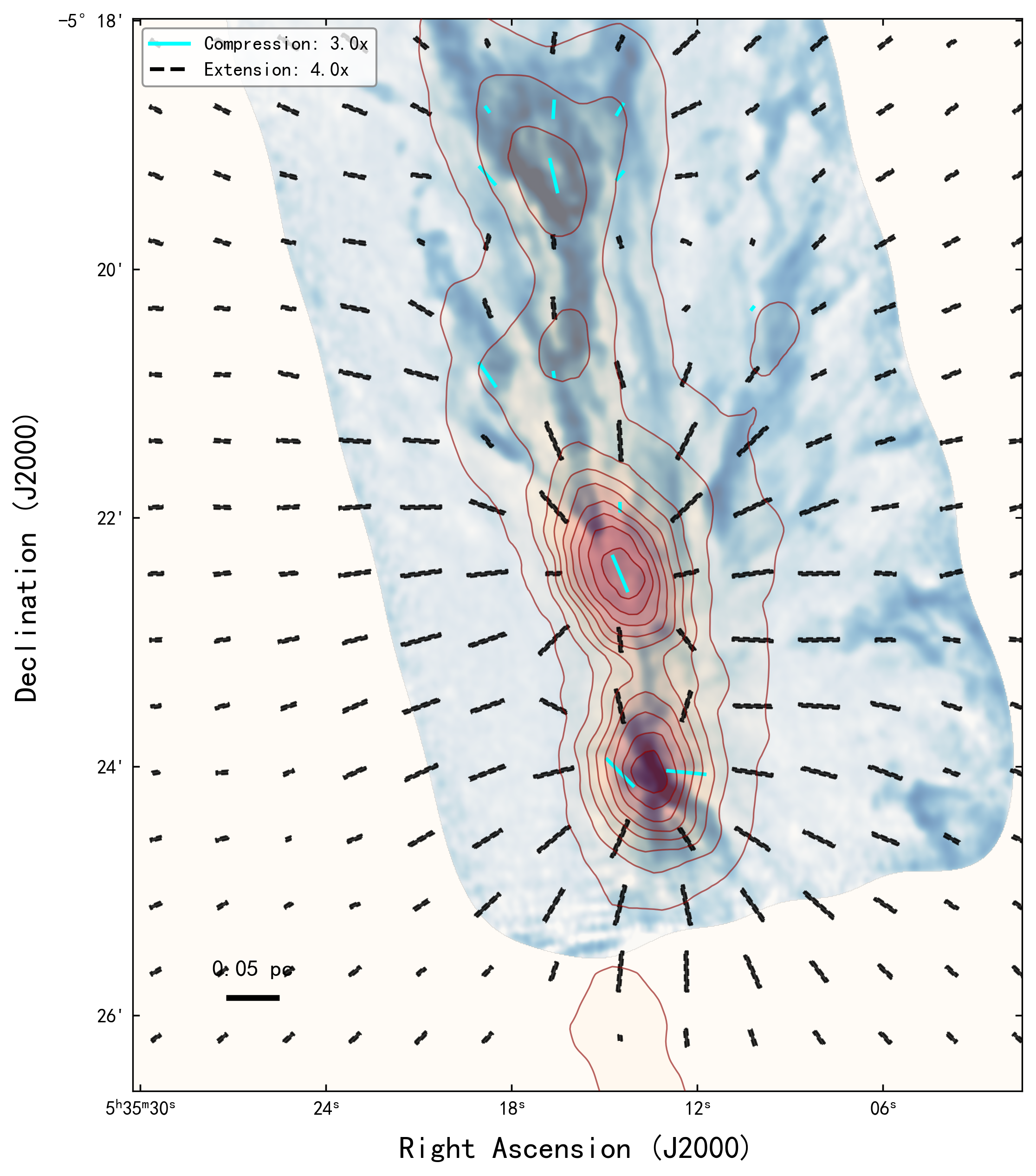}
\caption{\textbf{Spatial distribution of the tidal field geometry overlaid on the N$_2$H$^+$ integrated intensity map.} 
The segments represent the projected orientation of the eigenvector corresponding to the minimum eigenvalue ($\lambda_{\min}$). The length of each segment is proportional to the magnitude of $\lambda_{\min}$, with a reference scale shown in the top-left corner.
\textbf{Black segments (Extension):} Regions where $\lambda_{\min} < 0$, indicating the direction of tidal extension. These segments are predominantly aligned with the filamentary spines.
\textbf{Cyan segments (Compression):} Regions where $\lambda_{\min} > 0$, indicating that the tidal field is compressive along all three principal axes. These are typically associated with localized dense cores. Note that the compression magnitude, $|\lambda_{\min}|$, is determined by the full gravitational Hessian and therefore depends on the surrounding mass distribution rather than on density alone; the low-density upper region, though still compressive ( $\lambda_{\min} > 0$), therefore shows a systematically smaller $\lambda_{\min}$ than the denser core below (Figure 1c).}
\label{fig:eigenvectors}
\end{figure}

We use the eigenvector of $\lambda_{\min}$ to trace the extensive effect of tides in Figure \ref{fig:eigenvectors}. Surrounding the dense cores, the projected eigenvectors align with the observed fiber network, converging radially toward the central hubs. The 3D-to-2D projection effects tend to increase the apparent angular deviation between 3D vectors and observed structures. Despite this bias, the morphological correspondence implies that the observed fibers are being stretched and guided by the large-scale tidal environment.

\subsection{The Inside-out Transition Region} \label{subsec:inside}
\begin{figure*}[ht!]
    \centering
    \begin{subfigure}[b]{0.48\textwidth}
        \centering
        \includegraphics[width=\textwidth]{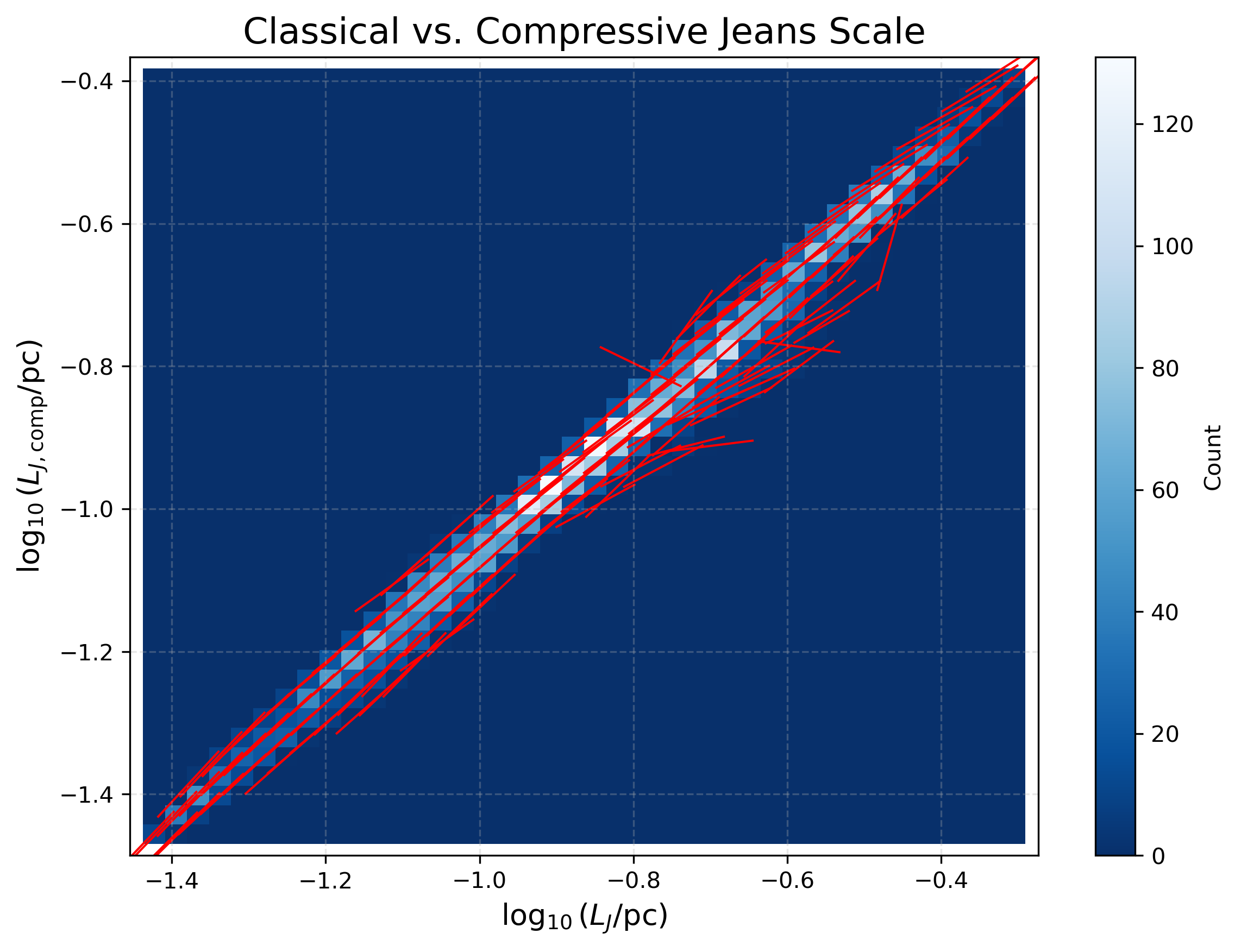} 
        \caption{Compressive Mode} 
        \label{fig:ACAc}
    \end{subfigure}
    \hfill
    \begin{subfigure}[b]{0.48\textwidth}
        \centering
        \includegraphics[width=\textwidth]{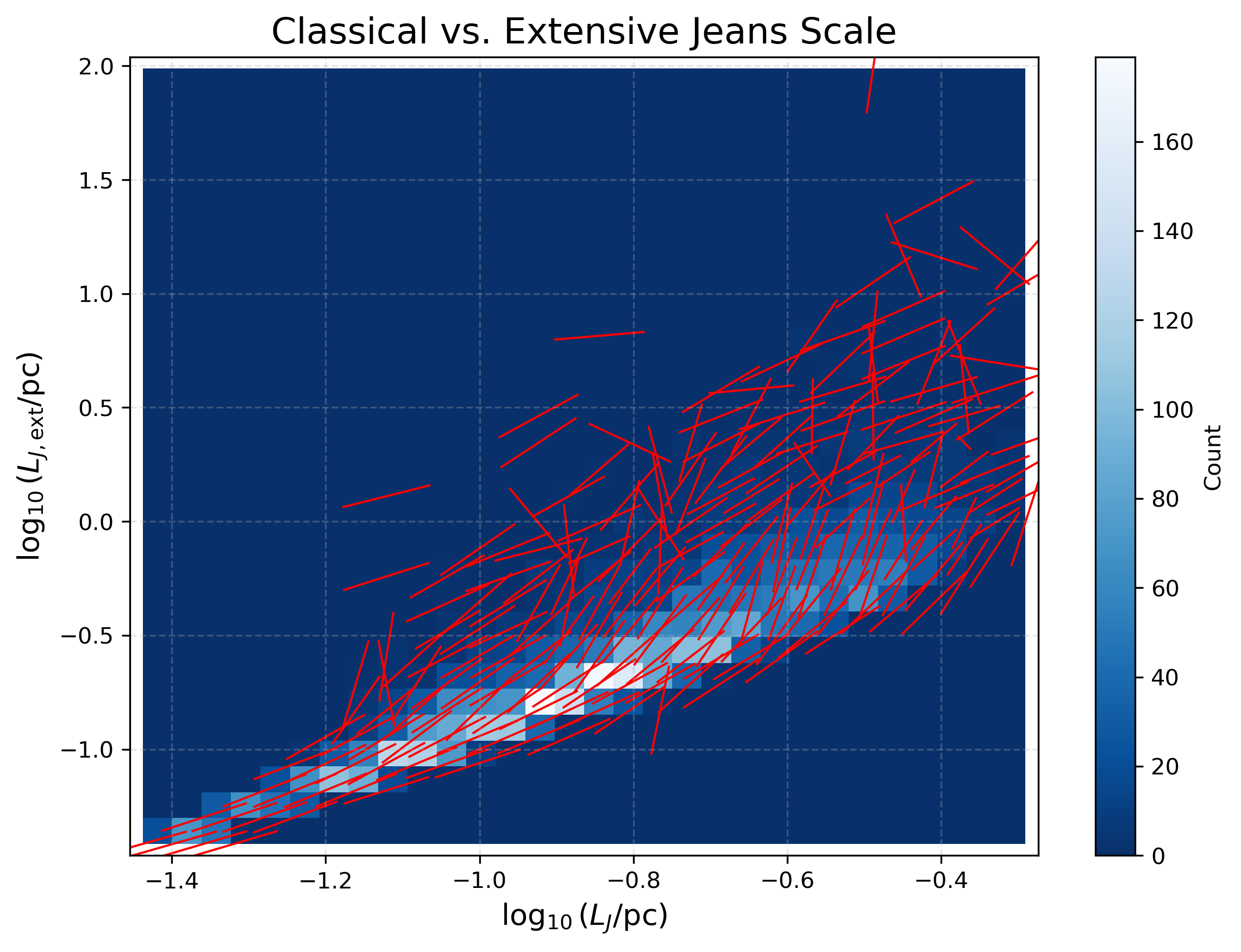} 
        \caption{Extensive Mode} 
        \label{fig:ACAe}
    \end{subfigure}
    \\[2ex]  
    \begin{subfigure}[b]{0.48\textwidth}
        \centering
        \includegraphics[width=\textwidth]{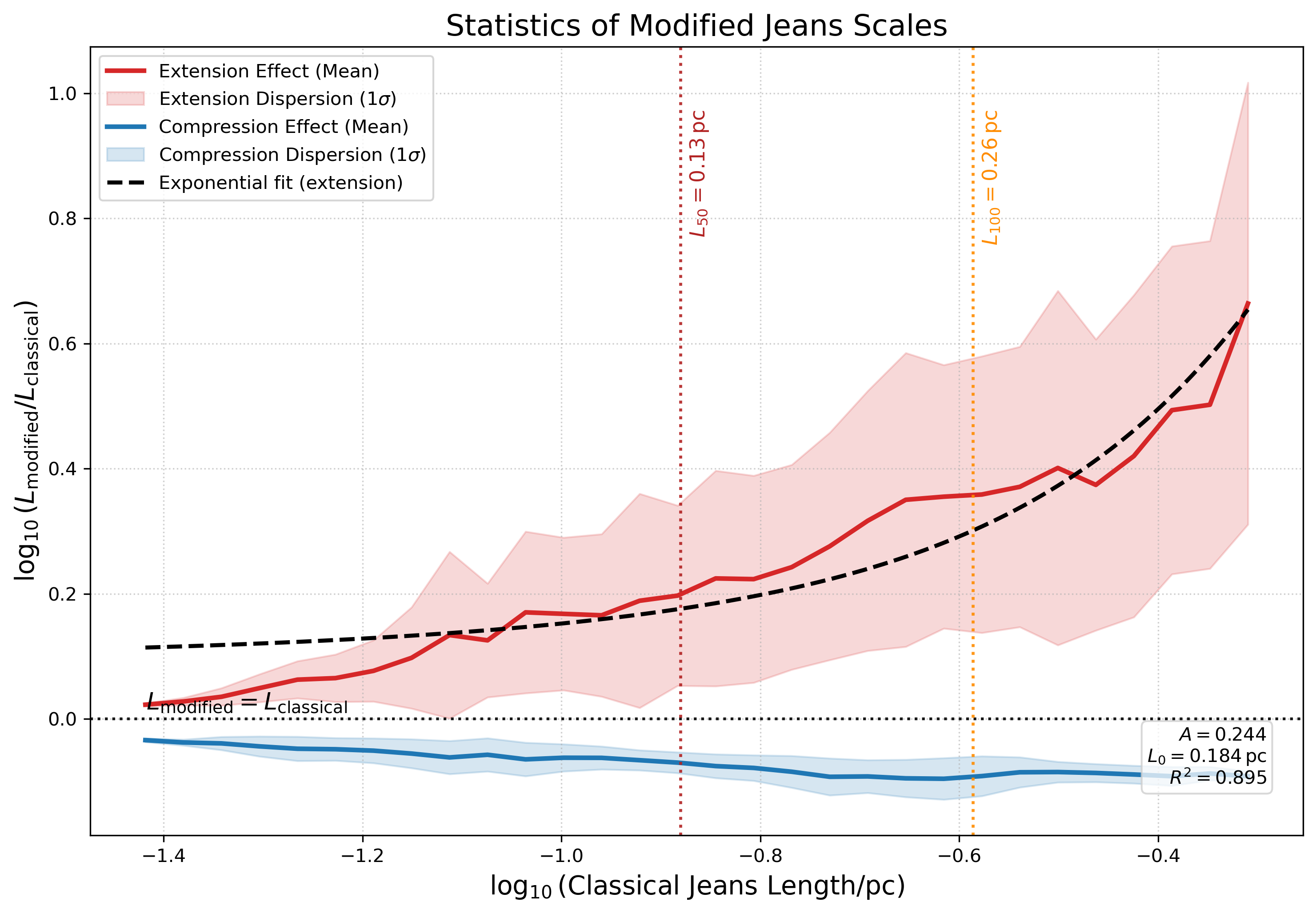} 
        \caption{Statistics of Modified Jeans Scales}
        \label{fig:aca_analysis}
    \end{subfigure}
    \hfill
    \begin{subfigure}[b]{0.48\textwidth}
        \centering
        \includegraphics[width=\textwidth]{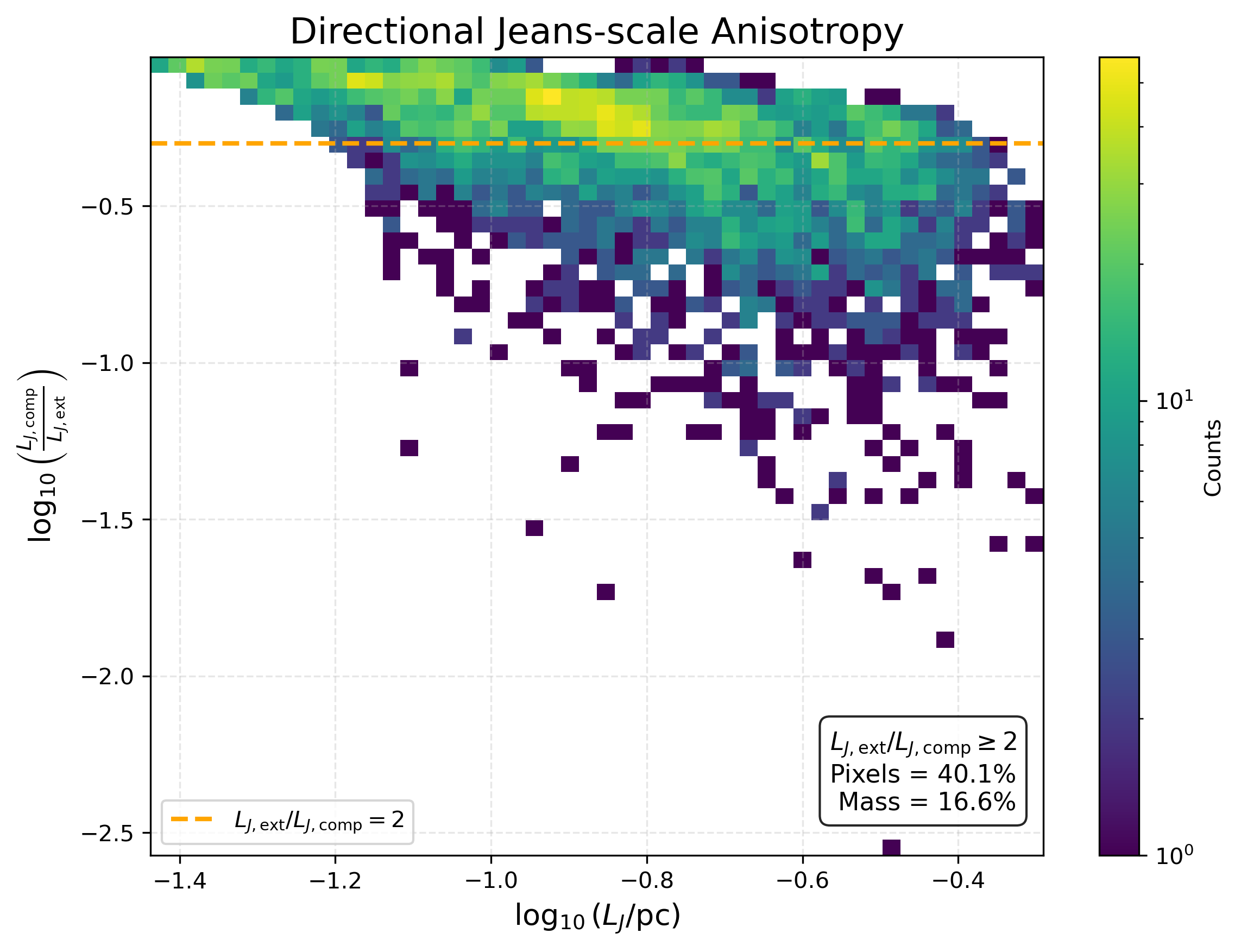}
        \caption{Axial Ratio} 
        \label{fig:ratio}
    \end{subfigure}
    \caption{\textbf{ACA analysis of Jeans length and global tidal statistics in OMC-1.} All panels are constructed using the same valid-pixel mask. For the ACA plots in panels (a) and (b), the overlaid red segments represent local correlation vectors derived from the variations between neighboring pixels. Their orientations trace the local co-variation of the classical and modified Jeans scales, rather than a global fit to the full distribution, thereby reducing the influence of large-scale spatial gradients.
    \textbf{(a) Compressive Mode:} Comparison between the compressive modified Jeans scale ($L_{J, \mathrm{comp}}$) and the classical Jeans scale ($L_J$). 
    \textbf{(b) Extensive Mode:} Comparison between the extensive tidal Jeans scale ($L_{J, \mathrm{ext}}$) and $L_J$. The two scales remain comparable at small $L_J$, whereas $L_{J,\rm ext}$ increasingly departs from the classical prediction toward larger $L_J$.
    \textbf{(c) Global Statistics:} Mean deviations of the directional modified Jeans scales from the classical Jeans scale, with shaded regions indicating the $1\sigma$ dispersion. The blue curve represents the compressive direction and the red curve the extensive direction. The black dashed curve shows the exponential fit to the extensive branch, $L_{J,\rm ext}/L_J-1=A\,e^{L_J/L_0}$.The vertical dotted lines mark $L_{50}\simeq0.13$\,pc and $L_{100}\simeq0.26$\,pc, where $L_{J,\rm ext}$ exceeds $L_J$ by 50\% and 100\%, respectively.
    \textbf{(d) Tidal Anisotropy:} Distribution of the directional Jeans-scale ratio as a function of the classical Jeans length. The ordinate shows $\log_{10}(L_{J,\rm comp}/L_{J,\rm ext})$, with the horizontal dashed line corresponding to $L_{J,\rm ext}/L_{J,\rm comp}=2$; pixels below this line are classified as strongly anisotropic.
    }
    \label{fig:jeans_scaling}
\end{figure*}

For consistency, all panels in Figure~\ref{fig:jeans_scaling} are constructed using the same valid-pixel mask. We retain only pixels for which both directional modified Jeans scales are real and finite, i.e., $4\pi G\rho+\mrev{\tilde{\lambda}_{\max}}>0$ and $4\pi G\rho+\mrev{\tilde{\lambda}_{\min}}>0$. Pixels that do not satisfy these conditions are excluded from the following Jeans-scale and anisotropy statistics.

In the compressive mode, we identify a close scaling between the tidally modified and classical Jeans lengths (Figure \ref{fig:ACAc}). This consistent scaling indicates that along the axis of maximum compression, tidal forces enhance self-gravity in a self-similar manner (see \ref{tidalgravity}).  

In contrast, the extensive mode exhibits a distinct inside-out transition (Figure \ref{fig:ACAe}). In high-density regions, the modified Jeans length remains comparable to the classical baseline. However, in lower-density regions, the modified Jeans length increases rapidly, indicating that the extensive tidal component becomes increasingly comparable to local self-gravity and more sensitive to environmental changes, reflecting a shift from a self-gravity-dominated interior to a tide-regulated exterior. 

To quantify this transition, we fit the deviation of the extensive Jeans scale from the classical prediction with an exponential form,
\begin{equation}
    \frac{L_{J,\rm ext}}{L_J}-1=A\,e^{L_J/L_0}.
\end{equation}
The fit yields $A=0.244$ and $L_0=0.184$\,pc, with $R^2=0.895$.

The fitted relation shows that the tidal modification increases continuously with increasing $L_J$, rather than exhibiting a sharp break. For reference, the extensive Jeans scale exceeds the classical value by 50\% at $L_J\simeq0.13$\,pc. More importantly, the modification becomes of order unity at $L_J\simeq0.26$\,pc, where $L_{J,\rm ext}/L_J=2$. We therefore infer that the transition toward strong tidal regulation occurs at $L_J \lesssim 0.26$ pc, while the precise transition scale may be affected by the finite spatial resolution. \rev{The spatial distribution of $L_J$ on the central slice, overlaid with illustrative contours at $L_J = 0.13$\,pc and $0.26$\,pc, is presented in Appendix~\ref{app:LJ_map} (Figure~\ref{fig:LJ_map}).}

At smaller $L_J$, the modified Jeans scale remains relatively close to the classical prediction, indicating that self-gravity provides the dominant contribution to the local instability. Toward larger $L_J$, the extensive tidal contribution becomes increasingly comparable to self-gravity and progressively regulates the fragmentation. Thus, the fitted trend describes a continuous transition from a self-gravity-dominated interior to a strongly tide-regulated exterior.

As noted previously, although ALMA provides higher angular resolution, its interferometric nature filters out extended, large-scale emission, making it insensitive to the bulk gas distribution of the molecular cloud. We therefore rely on \textit{Herschel} data to reconstruct the mass distribution, which recovers the total column density including the diffuse envelope. However, the \textit{Herschel} data have a resolution of $\sim0.07$\,pc, which introduces two main caveats. First, the geometric transition from fully compressive to extensive tidal deformation occurs close to the resolution limit. Along the $\lambda_{\min}=0$ boundaries, the classical Jeans length has a median value of $L_J=0.113$\,pc, with a 16--84\% range of $0.068$--$0.143$\,pc. The lower end of this range is therefore comparable to the $\sim0.07$\,pc \textit{Herschel} resolution. Consequently, the detailed morphology, number, and projected extent of the smallest fully compressive structures are expected to be sensitive to finite spatial resolution. High-resolution observations have directly resolved dense structures on substantially smaller scales in the OMC-1/2/3 complex \citep{Sato2023,Takemura2023}, demonstrating that compact substructures below the \textit{Herschel} resolution are physically plausible, although these observations do not by themselves determine their tidal-deformation regime. Second, finite resolution may also affect the characteristic Jeans lengths inferred from the modified-Jeans analysis. The extensive Jeans scale exceeds the classical value by 50\% at $L_J\simeq0.13$\,pc, which is only about twice the \textit{Herschel} resolution. The precise behavior near the lower end of the transition may therefore be resolution-sensitive. In contrast, the tidal modification becomes of order unity at $L_J\simeq0.26$\,pc, several times larger than the resolution scale. We therefore regard the transition to the strongly tide-regulated regime near $\sim0.26$\,pc as more robust, while recognizing that its precise numerical value may still be affected by finite spatial resolution.

\subsection{The Nested Matryoshka Model} \label{subsec:transition}

\begin{figure*}[ht!]
    \centering
    \includegraphics[width=\textwidth]{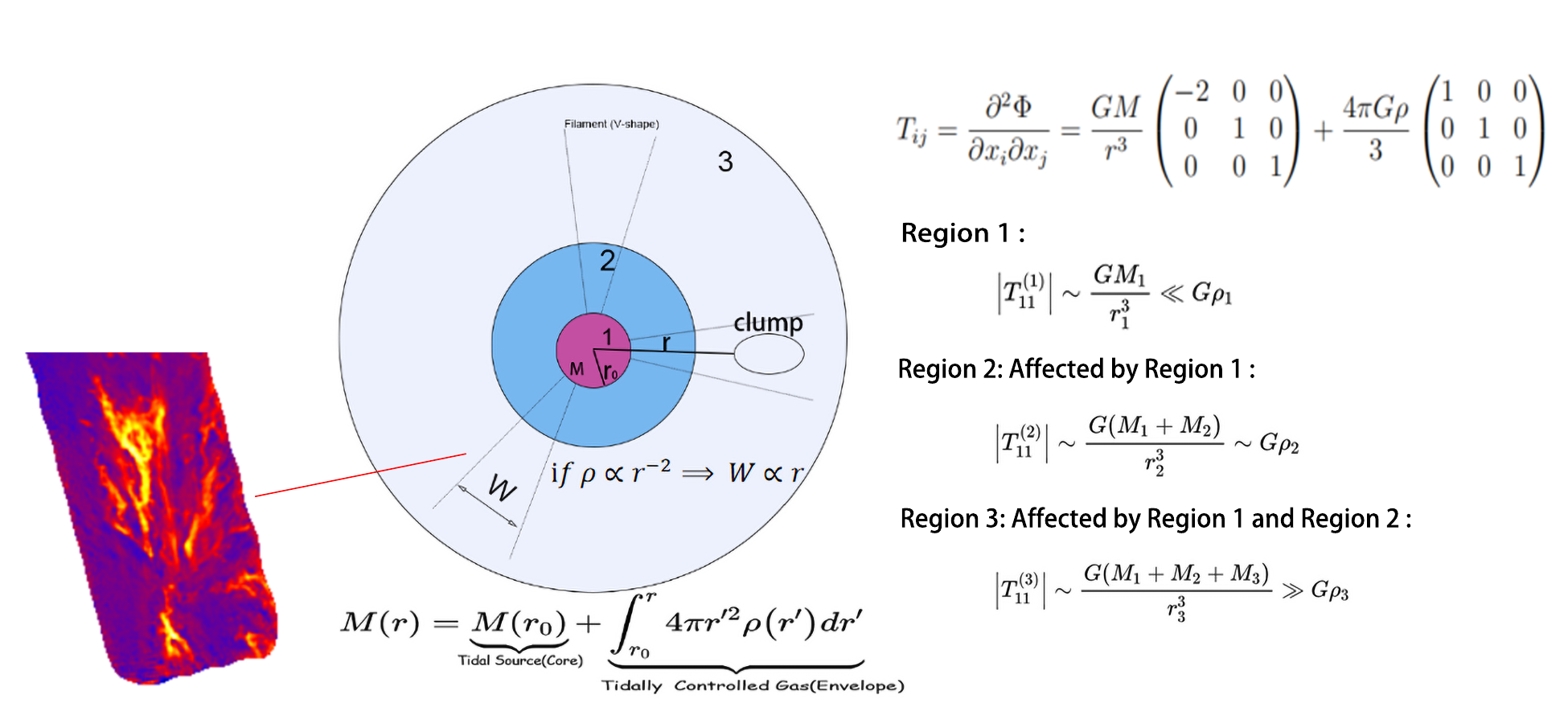}
    \caption{\textbf{The Nested Matryoshka Model.} 
    This model identifies three dynamical regimes defined by the competition between the local self-gravity($G\rho$) and the cumulative tidal field($T_{ij}$).
    \textbf{(Region 1):} $G\rho_1 \gg |T_{11}|$; local self-gravity dominates, leading to isotropic collapse.
    \textbf{(Region 2) Affected by Region 1:} $G\rho_2 \sim |T_{11}|$; where tidal screening scenario occurs.
    \textbf{(Region 3) Affected by Region 1 and Region 2:} $G\rho_3 \ll |T_{11}|$; tidal-dominated regime where large-scale filamentary structures are formed.
    }
    \label{fig:Matryoshka}
\end{figure*}

We propose a nested ``Matryoshka'' model (Figure \ref{fig:Matryoshka}) \rev{as an idealized model} to describe the tidal effect. \rev{Because OMC-1 hosts multiple dense condensations embedded within an elongated ridge rather than a single isolated core, the concentric spherical geometry in Figure~\ref{fig:Matryoshka} is schematic: its purpose is to clarify the local dynamical competition between self-gravity ($G\rho$) and the cumulative tidal field ($T_{ij}$), rather than to prescribe a literal concentric spatial partition of the cloud.} While the model adopts a spherical geometry to describe the source of the tidal field, the tidal effect itself is inherently anisotropic: the point-source tidal tensor takes the form $\mathrm{diag}(-2, 1, 1) \times GM/r^3$, producing stretching along the radial direction and compression along the two transverse axes. This anisotropy corresponds precisely to the $(-,+,+)$ filamentary mode identified in Section~\ref{subsec:tidal}, naturally driving gas into filamentary structures that converge toward the central hub.

\textbf{Region 1} corresponds to the dense core dominated by its local mass, ($G\rho_1 \gg |T_{11}^{1}|$). \textbf{Region 2} is a transition shell where local gravity $G\rho_2$ becomes comparable to the tidal force generated by the enclosed mass, scaling as $|T_{11}^{(2)}| \sim G (M_1+M_2) /r_2^3$. This transition is analogous to the tidal-screening mechanism proposed by \citet{Lee2018}, and more generally to the tidal regulation of fragmentation discussed by \citet{Zavala2023}, in the sense that tidal fields can modify the collapse of local density fluctuations. In our model, however, the tidal field is generated by the cumulative cloud mass distribution rather than by a single central source; therefore, the tidal regulation is not confined to a finite screening region but continues into the outer envelope. The outermost domain, Region 3, represents the regime in which the cumulative tidal deformation becomes dominant over local self-gravity, scaling as $|T_{11}^{3}| \sim G(M_1+M_2+M_3)/r_3^3$.

The total mass $M(r)$ is defined by the core mass and the tidally controlled gas: $M(r) = M(r_0) + \int_{r_0}^r 4\pi r'^2 \rho(r') dr'$. As this tidally controlled gas continues to accumulate, it increases the total mass $M(r)$, thereby reinforcing the large-scale gravitational field that dictates the formation of filamentary structures. 

\rev{The three regimes of the model can be related to our observations in OMC-1 via the dimensionless ratio $\tilde{R} \equiv |\tilde{\lambda}_{\min}|/(4\pi G\rho)$ (for $\tilde{\lambda}_{\min} \le 0$; see also the spatial $L_J$ distribution in Appendix~\ref{app:LJ_map}, Figure~\ref{fig:LJ_map}). Specifically, Region~1 ($\tilde{R} < 1/3$, equivalent to $\lambda_{\min} > 0$) corresponds observationally to the localized, fully compressive $(+,+,+)$ islands along the dense ridge ($\sim 5.7\%$ of the central-slice pixels and $\sim 43.1\%$ of the slice mass). Region~2 ($1/3 \le \tilde{R} < 1$) traces the surrounding transition zones ($\sim 20.7\%$ of the pixels and $\sim 39.1\%$ of the mass), bounded inward by $\lambda_{\min}=0$ (median $L_J \simeq 0.113$\,pc) and spanning the $L_J \simeq 0.13$--$0.26$\,pc interval where extensive tides increasingly modify local fragmentation. Finally, Region~3 ($\tilde{R} \ge 1$, i.e., $4\pi G\rho + \tilde{\lambda}_{\min} \le 0$) corresponds to the extended tide-dominated envelope ($\sim 73.6\%$ of the pixels and $\sim 17.7\%$ of the mass, broadly outside $L_J \sim 0.26$\,pc), where longitudinal Jeans instability is suppressed and gas is guided along converging filaments.}

Furthermore, \rev{within this idealized outer envelope,} by assuming a power-law density profile $\rho \propto r^{-k} $, the classical Jeans scale follows $ L_{J} \propto \rho^{-1/2} \propto r^{k/2}$. Specifically, adopting the classical isothermal sphere assumption where $k = 2$, the classical Jeans scale grows linearly with the radius, thus the width of filament $W(r) \propto r$, resulting in V-shape morphology. \rev{This scaling provides a simple interpretation for outward-flaring structures,} consistent with observations of streamers at smaller scales \citep{Valdivia_Mena_2022}, and with the overall morphology of OMC-1 revealed in Figure~\ref{fig:overview}. Thus, the diverse feature categorized as streamers, fibers, or filaments represent different observational manifestations of the same forming mechanism \citep{li2025tidallycontrolledfragmentationblackholes}.

\subsection{Anisotropic Tidal Fragmentation in OMC-1} \label{subsec:fragmentation}
The anisotropic tidal field regulates both the geometry and the characteristic scale of fragmentation in OMC-1. The geometric transition from fully compressive ($\lambda_{\min}>0$) to extensive ($\lambda_{\min}<0$) tidal deformation occurs over a finite range of classical Jeans lengths. Along the $\lambda_{\min}=0$ boundaries, the classical Jeans length has a median value of $L_J=0.113$~pc and a 16--84\% range of $0.068$--$0.143$~pc.

At these relatively small Jeans lengths, local self-gravity remains dominant even though tidal extension has begun to appear. As shown in Section~\ref{subsec:inside}, the influence of the external tidal field then increases continuously with $L_J$. When $L_J$ reaches $\sim0.26$~pc, the modification of the extensive Jeans scale becomes of order unity, marking the transition to a strongly tide-regulated regime. This behavior describes an inside-out evolution from a self-gravity-dominated interior to a tide-regulated exterior. We stress that the $\sim0.26$\,pc value refers to the classical Jeans length associated with this dynamical transition, rather than to the physical width of a filament. The two quantities describe different physical properties: $L_J$ is determined by the local density and temperature and characterizes gravitational instability, whereas the filament width is a directly measured morphological scale. Observationally, filament widths of order $\sim0.1$\,pc have frequently been reported in nearby molecular clouds from \textit{Herschel} observations \citep{Arzoumanian2011,Arzoumanian2019}, although the universality of such a characteristic width remains debated. In OMC-1, the filamentary network is further resolved into velocity-coherent fibers with characteristic widths of $\sim0.035$\,pc \citep{Hacar2018}. Therefore, the $\sim0.26$\,pc Jeans scale identified here should not be interpreted as a characteristic filament or fiber width; rather, it marks the dynamical condition under which tidal regulation of local fragmentation becomes strong. To quantify the strength of tidal anisotropy, we use the directional Jeans-scale ratio $L_{J,\rm ext}/L_{J,\rm comp}$. Pixels with $L_{J,\rm ext}/L_{J,\rm comp}\geq 2$ are classified as strongly anisotropic. Among the pixels for which both directional Jeans scales are well defined, these strongly anisotropic pixels account for $40.1\%$ of the valid pixels and $16.6\%$ of the corresponding slice mass (Figure~\ref{fig:ratio}).

Finally, we evaluate the impact of these forces on collapse. The compressive tides boost local self-gravity by $\sim 40\%$. This effect is significant but hard to isolate from self-gravity through order of magnitude observations. To quantify the net effect of the counteracting compressive and extensive tides components, we consider the modified Jeans mass. Under anisotropic tidal fields, the effective Jeans mass in the filamentary regime scales with the modified dimensions:

\begin{equation}
M_{J,\mathrm{mod}} \simeq \rho\,
L_{J,\mrev{\tilde{\lambda}_{\max}}}\,
L_{J,\mrev{\tilde{\lambda}_{\mathrm{mid}}}}\,
L_{J,\mrev{\tilde{\lambda}_{\min}}}
\end{equation}

where $L_{J,\mrev{\tilde{\lambda}_i}}=L_J\left(1+\mrev{\tilde{\lambda}_i}/4\pi G\rho\right)^{-1/2}$ is the Jeans length modified by the $i$-th \rev{anisotropic} tidal eigenvalue. In the Matryoshka Model, the point-source tidal geometry implies $\mrev{\tilde{\lambda}_{\mathrm{mid}}} = \mrev{\tilde{\lambda}_{\max}}$, giving $L_{J,\mrev{\tilde{\lambda}_{\mathrm{mid}}}} = L_{J,\mrev{\tilde{\lambda}_{\max}}}$. However, this assumption does not strictly hold in realistic regions such as OMC-1.

Normalizing against the classical isotropic Jeans mass ($M_J \simeq \rho L_J^3$) isolates the tidal contribution:
\begin{equation}
\frac{M_{J,\mathrm{mod}}}{M_J} \simeq
\left(1+\frac{\mrev{\tilde{\lambda}_{\max}}}{4\pi G\rho}\right)^{-1/2}
\left(1+\frac{\mrev{\tilde{\lambda}_{\mathrm{mid}}}}{4\pi G\rho}\right)^{-1/2}
\left(1+\frac{\mrev{\tilde{\lambda}_{\min}}}{4\pi G\rho}\right)^{-1/2}
\end{equation}

Evaluating this ratio across the extensive envelope of the OMC-1 cloud yields an maximum enhancement factor of less than $\sim 3$. This indicates that while tides fundamentally shift the collapse geometry from spherical to filamentary, they do not significantly alter the ultimate collapse threshold.

\section{Conclusions} \label{sec:conclusion}
In this work, we have investigated the role of anisotropic environmental tides in regulating the fragmentation and structural evolution of the OMC-1 region. By performing a 3D reconstruction of the cloud density structure and calculating the tidal tensor eigenvalues, we have quantified the interplay between tidal forces and self-gravity. Our main conclusions are summarized as follows:

\begin{enumerate}
    \item \textbf{Tidal Environment and Hub-Filament Morphology:} The tidal field in OMC-1 is anisotropic. Fully compressive ``islands'' (the core mode, $\lambda_{\min}>0$) occupy $\sim 5.7 \%$ of the pixels on the analyzed central slice and $\sim 43.1 \%$ of the slice mass. The remaining $\sim 94.3\%$ of the pixels ($\sim 56.8 \%$ of the slice mass) is dominated by an extensive regime (the filamentary mode, $\lambda_{\min}<0$). Notably, no significant sheet-like mode is present.
    
    \item \textbf{The Inside-Out Transition Region:} The transition from fully compressive to extensive tidal deformation occurs over a finite range of classical Jeans lengths, with a median $L_J \simeq 0.113$~pc along the $\lambda_{\min}=0$ boundaries. At these relatively small Jeans lengths, local self-gravity remains dynamically important despite the onset of tidal extension. As $L_J$ increases, the extensive tidal contribution becomes progressively more important, producing a continuous transition from a self-gravity-dominated interior to a tide-regulated exterior. An exponential fit to the deviation of $L_{J,\mathrm{ext}}$ from the classical Jeans scale shows that the tidal modification becomes of order unity at $L_J \simeq 0.26$~pc, implying that the transition toward strong tidal regulation occurs at $L_J \lesssim 0.26$~pc, with the precise scale limited by the spatial resolution.
    
    \item \textbf{The Matryoshka Model:} We proposed \rev{an idealized} three-layer ``Matryoshka'' model to \rev{conceptually synthesize} the tidal influence: an inner self-gravity-dominated core (Region 1), a transition zone where local self-gravity becomes comparable to the cumulative tidal deformation (Region 2), and an outer envelope increasingly regulated by the cumulative tidal field (Region 3). \rev{Although schematic in its concentric geometry, these three regimes correspond dynamically in the non-spherical, multi-core structure of OMC-1 to the localized $(+,+,+)$ dense islands ($\lambda_{\min}>0$; Region 1), the surrounding ridge transition spanning $L_J \simeq 0.13$--$0.26$\,pc where extensive tides progressively modify fragmentation (Region 2), and the extended outer envelope ($L_J > 0.26$\,pc; Region 3) where longitudinal collapse is suppressed (Appendix~\ref{app:LJ_map}).} Unlike the classical tidal-screening picture associated with a single central source, the tidal field in OMC-1 is generated by the distributed cloud mass and therefore continues to regulate the gas beyond the transition region. Under the assumption of an isothermal density profile ($k=2$), the outer tide-regulated regime exhibits a V-shaped divergence in filament width ($W(r)\propto r$), providing an idealized geometric interpretation for streamers, fibers, and filaments.
    
    \item \textbf{Filamentary Fragmentation Mode in OMC-1:} Quantitatively, the environment tidal field provides a significant lateral compressive boost, equivalent to $\sim 40\%$ of the local self-gravity. While the change of the Jeans length on the compressive side is not dramatic, tides radically change the way gas collapses, leading to the formation of filamentary structures. We note that although tides can theoretically promote both filamentary ($-, +, +$) and sheet-like ($-, -, +$) fragmentation, the most likely fragmentation mode is filamentary due to spatial symmetry. Thus, tides offer a natural explanation for the existence of hub-filament systems. In the tide-dominated envelope, the reduced compressive Jeans length offsets longitudinal tidal stretching. Consequently, the fragmentation mass only deviates from classical predictions by at most a factor of $3$, preserving the cloud's fundamental star-forming capability despite its radical morphological shift.

\end{enumerate}

These results demonstrate that environmental tides play an indispensable regulatory role in OMC-1, determining the specific morphology of the collapsing gas and facilitating the continuous mass accumulation required for star formation. Previous studies have attributed the filamentary structure of OMC-1 to a combination of mechanisms including supersonic turbulence, magnetic fields, and localized self-gravity \citep{Bally2008, MacLow2004,soler,Hacar2018}. Our results demonstrate that the large-scale gravitational tidal field offers a complementary and unifying dynamical perspective, naturally accounting for the observed hub-filament morphology without invoking additional complex mechanisms.

\begin{acknowledgments}
G.-X.L. acknowledges support from NSFC grant No. 12273032. M.Z. acknowledges support from the National Natural Science Foundation of China (NSFC) grant No. 12503029. This research has made use of the \textit{Herschel} Gould Belt Survey archive and the N$_2$H$^+$ dataset provided by the Orion 4D Project \citep{Hacar2018}. \textit{Herschel} is an ESA space observatory with science instruments provided by European-led Principal Investigator consortia and with important participation from NASA. 
\end{acknowledgments}

\facilities{\textit{Herschel} (SPIRE and PACS), ALMA, IRAM:30m}

\software{SciPy \citep{Virtanen2020}, NumPy \citep{harris2020array}, Matplotlib \citep{Hunter2007}, Constrained Diffusion Decomposition (CDD) code \citep{Li2022}, volume density mapper\citep{Li2025,Zhao2026}, Adjacent Correlation Analysis (ACA) code \citep{Li2025b}.}

\appendix
\section{Reconstruction Implementation and Validation} \label{app:reconstruction}
The 3D density reconstruction follows the framework established and rigorously validated by \citep{Li2025,Zhao2026}. This methodology addresses the inherent degeneracy of 2D-to-3D deprojection through a physically motivated approach, implemented in two sequential steps:

\textbf{1. Multi-scale Decomposition:} 
First, using the Constrained Diffusion Decomposition (CDD) method \citep{Li2022}, we decompose the observed surface density map into a series of component maps that isolate structures of distinct physical scales. Specifically, the $n$-th component map captures structures with characteristic transverse sizes ranging from $2^{n-1}$ to $2^n$ pixels. 

Beyond these discrete scales, the decomposition yields a residual map. This residual map captures the diffuse, large-scale background emission that exceeds the largest defined spatial scale of the decomposition hierarchy. A key advantage of this framework is its strict flux conservation: the sum of all the scale-dependent components and the background residual faithfully recovers the original observed column density. Consequently, the numerical error associated with this decomposition step is negligible, ensuring that no structural information is lost during processing.

\begin{figure}[ht!]
    \centering
    \includegraphics[width=0.95\textwidth]{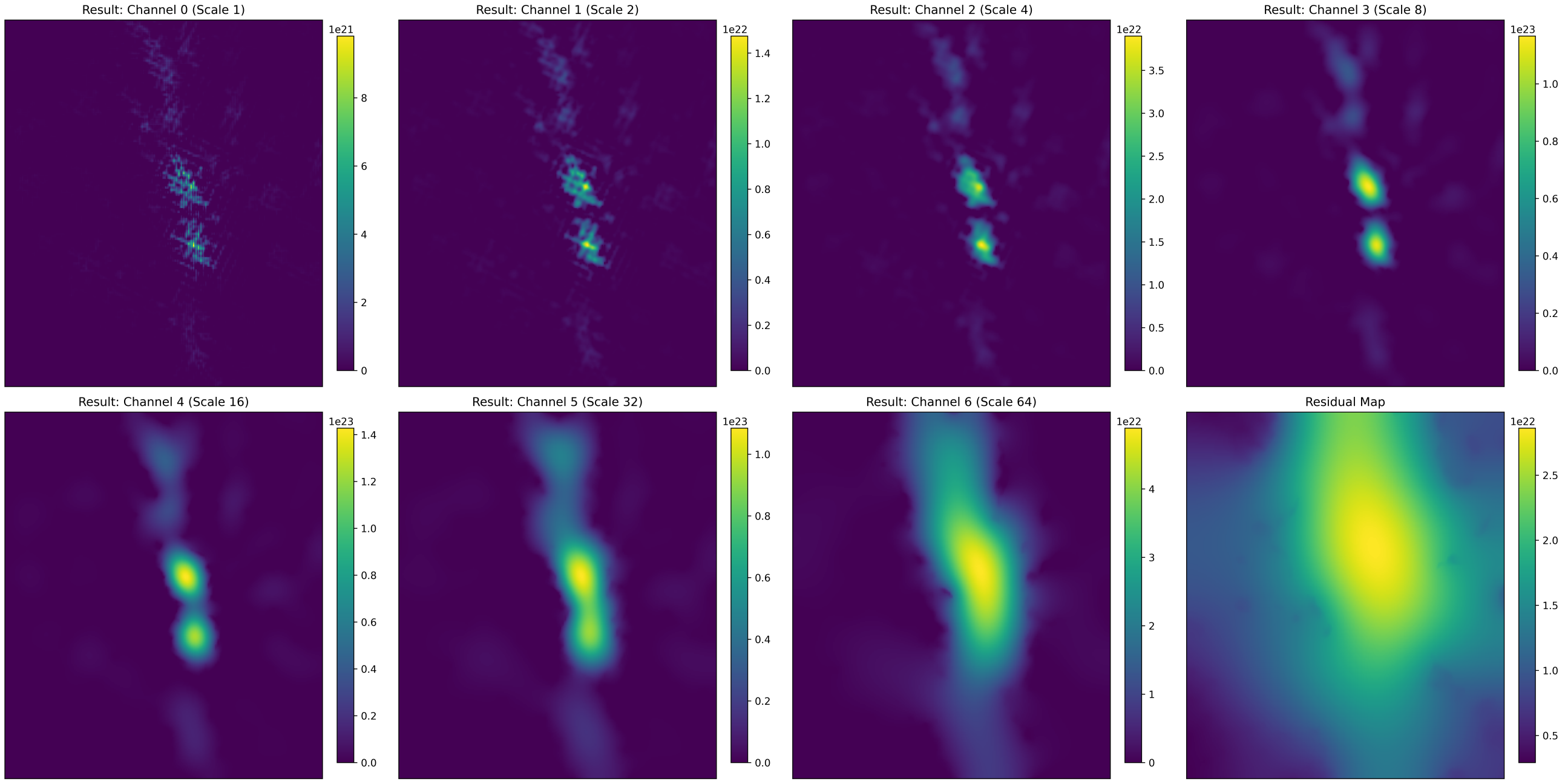} 
    \caption{The component maps derived from the Constrained Diffusion Decomposition (CDD) of the OMC-1 column density. 
    The maps isolate structures of increasing transverse sizes ($l_n$), ranging from small-scale fluctuations to the large-scale background. These components serve as the basis for the layer-by-layer 3D reconstruction.}
    \label{fig:decomposition}
\end{figure}

The multi-scale nature of this decomposition is illustrated in Figure \ref{fig:decomposition}, which displays the component maps corresponding to different spatial scales alongside the background residual.

\textbf{2. Three-Dimensional Reconstruction:} 
Second, the volumetric density structure is constructed by reprojecting the CDD component maps into 3D space. Based on the isotropy of turbulent clouds, the line-of-sight depth of a structure is assumed to be comparable to its transverse scale. Consequently, the $n$-th component map is expanded along the line of sight using a Gaussian profile with a dispersion of $\sigma_n \approx 2^n$ pixels.

The validity and quantitative uncertainty of this reconstruction framework have been systematically evaluated by \citet{Li2025} using synthetic observations derived from magnetohydrodynamic (MHD) turbulence simulations. By comparing the reconstructed fields against the ground-truth 3D simulation data, their analysis reveals that the method recovers the probability density function (PDF) of the gas with high fidelity. Quantitatively, the reconstructed mean density is accurate to within $\sim 0.1$~dex, with a typical point-to-point dispersion of $\sim 0.2-0.3$~dex.

Crucially, the primary focus of our analysis, the tidal tensor $T_{ij}$, is derived from the gravitational potential $\Phi$. While we compute $\Phi$ by solving the Poisson equation using Fast Fourier Transform (FFT) methods, this operation is mathematically equivalent to a convolution with the Green's function ($\Phi \propto \rho * r^{-1}$). 
This process acts as a global low-pass filter, effectively smoothing out the localized, high-frequency fluctuations inherent in the density reconstruction. This property is particularly vital for preserving the geometry of the field. Benchmark tests \citep{Li2025, Zhao2026} demonstrate that the 3D reconstruction and FFT calculations recover the tidal eigenvectors with high fidelity, free from numerical distortion. Consequently, ensuring that the observed alignment between the tidal field and fiber structures is a robust physical feature rather than a numerical artifact. Additionally, this robustness supports the robustness of the inferred transition to strong tidal regulation.

\section{Proportionality between Compressive Tidal Forcing and Self-Gravity}\label{tidalgravity}

We show here that, under a power-law density profile, the compressive eigenvalue of the external tidal tensor is proportional to the self-gravity term. This scaling underlies the self-similar relation between the tidally modified and classical Jeans lengths observed in Figure~\ref{fig:ACAc}.

Consider a spherically symmetric density distribution $\rho \propto r^{-k}$. The mass enclosed within radius $r$ scales as
\begin{equation}
    M(<r) \propto \int_0^r \rho(r')\,r'^2\,dr' \propto r^{3-k}.
\end{equation}

For a spherical mass distribution, the maximum compressive eigenvalue of the full gravitational Hessian is the transverse component,
\begin{equation}
    \lambda_{\mathrm{comp}}  = \frac{GM(<r)}{r^3}    \propto r^{-k}  \propto \rho .
\end{equation}

The eigenvalue entering the tidally modified Jeans criterion is, however, that of the \rev{trace-free} external tidal tensor,
\begin{equation}
    \mrev{\tilde{T}_{ij}}= T_{ij}-\frac{4\pi G\rho}{3}\delta_{ij},
\end{equation}
so that
\begin{equation}
    \mrev{\tilde{\lambda}_{\mathrm{comp}}} = \lambda_{\mathrm{comp}} -\frac{4\pi G\rho}{3}.
\end{equation}

For $\rho \propto r^{-k}$, the enclosed mass can be written as
\begin{equation}
    M(<r)= \frac{4\pi}{3-k}\rho r^3,
\end{equation}
and therefore
\begin{equation}
    \mrev{\tilde{\lambda}_{\mathrm{comp}}}=4\pi G\rho\left(\frac{1}{3-k}-\frac{1}{3}  \right) = 4\pi G\rho\frac{k}{3(3-k)}.
\end{equation}
   Thus,
\begin{equation}
    \mrev{\tilde{\lambda}_{\mathrm{comp}}} \propto 4\pi G\rho,
\end{equation}
showing that the external compressive tidal contribution has the same density dependence as the self-gravity term.

The tidally modified Jeans length along the maximum-compression direction is
\begin{equation}
    L_{J,\mathrm{comp}}=\frac{2\pi c_s}{\sqrt{4\pi G\rho+\mrev{\tilde{\lambda}_{\mathrm{comp}}}}}=L_J\left(1+\frac{\mrev{\tilde{\lambda}_{\mathrm{comp}}}}{4\pi G\rho}\right)^{-1/2},
\end{equation}
where
\begin{equation}
    L_J=\frac{2\pi c_s}{\sqrt{4\pi G\rho}}= c_s\sqrt{\frac{\pi}{G\rho}}
\end{equation}
is the classical Jeans length.

Because $\mrev{\tilde{\lambda}_{\mathrm{comp}}}/(4\pi G\rho)$ is independent of density for a fixed power-law index $k$, we obtain
\begin{equation}
    L_{J,\mathrm{comp}}\propto \rho^{-1/2}\propto L_J.
\end{equation}

This predicts a power-law index of unity between $L_{J,\mathrm{comp}}$ and $L_J$, consistent with the approximately linear relation observed in Figure~\ref{fig:ACAc}.

\section{Distributions of the Tidal-Tensor Eigenvalues} \label{app:eigenvalue_histograms}

\begin{figure}[ht!]
    \centering
    \includegraphics[width=\textwidth]{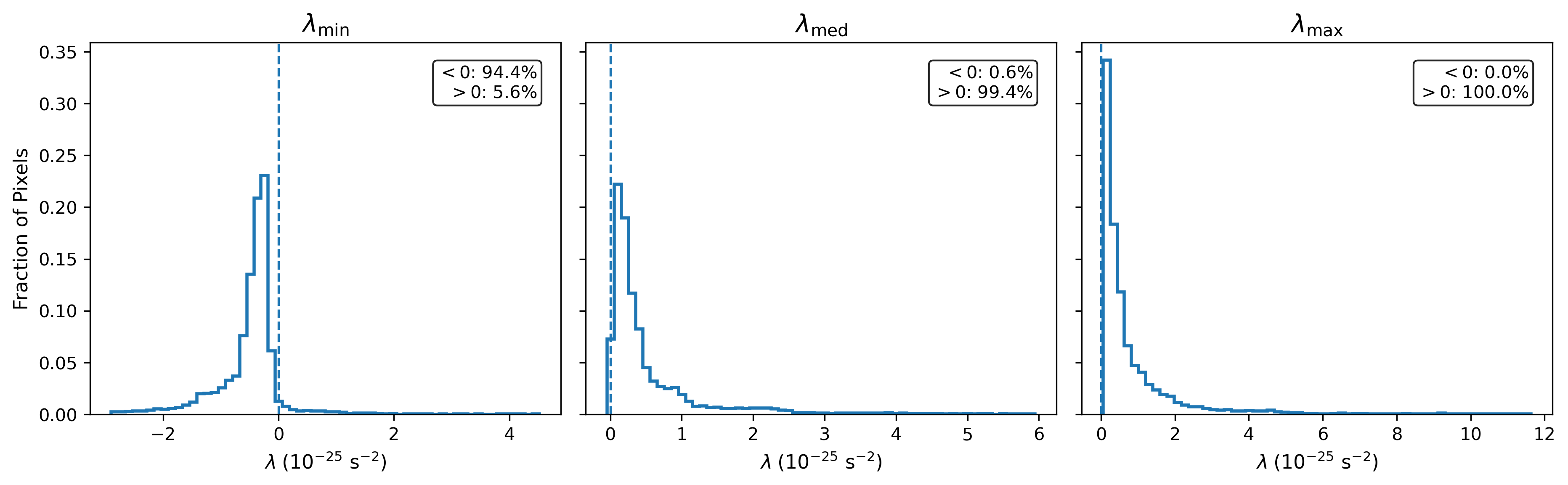}
    \caption{Distributions of the three eigenvalues of the full gravitational Hessian, $\lambda_{\min}$, $\lambda_{\mathrm{mid}}$, and $\lambda_{\max}$, on the central slice. All $150\times130=19500$ pixels are included. The dashed vertical lines indicate $\lambda=0$.}
    \label{fig:eigenvalue_histograms}
\end{figure}

Figure~\ref{fig:eigenvalue_histograms} shows the distributions of the three eigenvalues of the full gravitational Hessian on the same central slice used for the spatial tidal-mode analysis. All $150\times130=19500$ pixels are included without applying any additional density or Jeans-scale selection.

The minimum eigenvalue, $\lambda_{\min}$, is negative over most of the slice, whereas $\lambda_{\mathrm{mid}}$ (labeled $\lambda_{\mathrm{med}}$ in Figure~\ref{fig:eigenvalue_histograms}) and $\lambda_{\max}$ are predominantly positive. Specifically, $\lambda_{\min}$ is negative in approximately 94.3\% of the pixels and positive in 5.7\%, while $\lambda_{\mathrm{mid}}$ is positive in 99.4\% and $\lambda_{\max}$ is positive throughout the slice. These distributions quantitatively demonstrate that the dominant tidal geometry is the $(-,+,+)$ configuration, with extension along one principal direction and compression along the other two.

\section{Spatial Distribution of the Classical Jeans Length} \label{app:LJ_map}

\begin{figure}[ht!]
    \centering
    \includegraphics[width=0.62\textwidth]{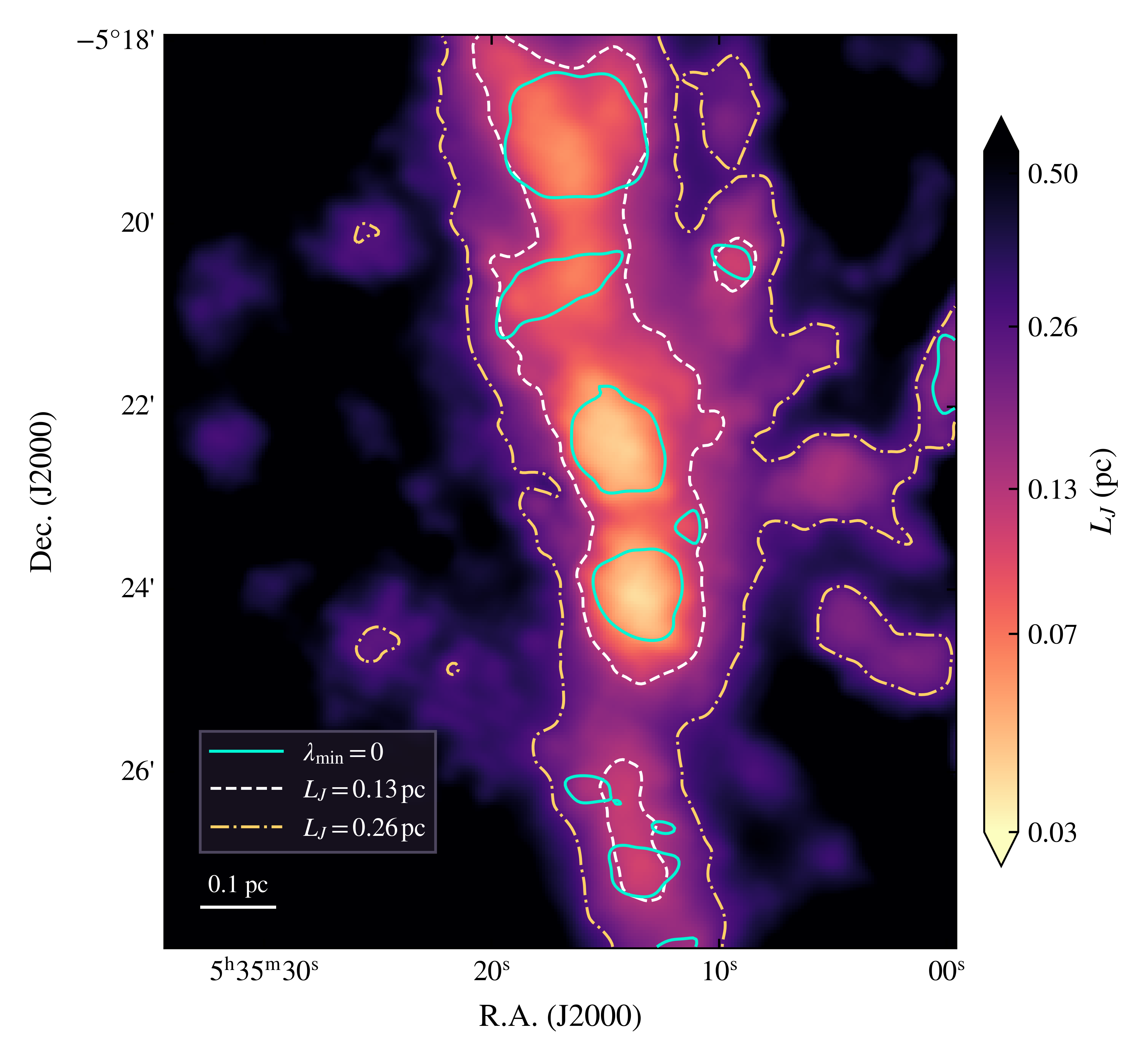}
    \caption{\rev{Spatial distribution of the classical Jeans length ($L_J$) on the central slice of OMC-1. Overlaid contours mark $\lambda_{\min} = 0$ (cyan solid), $L_J = 0.13$\,pc (white dashed), and $L_J = 0.26$\,pc (gold dash-dotted), where the fitted extensive Jeans scale $L_{J,\mathrm{ext}}$ exceeds $L_J$ by $50\%$ and $100\%$, respectively. These contours trace a continuous trend rather than discrete thresholds, illustrating the transition from the self-gravity-dominated cores to the tide-regulated outer envelope.}}
    \label{fig:LJ_map}
\end{figure}

\rev{To visually connect the characteristic classical Jeans lengths derived in Section~\ref{subsec:inside} and the dynamical regimes of Section~\ref{subsec:transition} to the cloud morphology, Figure~\ref{fig:LJ_map} presents the spatial distribution of the classical Jeans length ($L_J$) on the central slice of OMC-1, overlaid with contours at $\lambda_{\min} = 0$, $L_J = 0.13$\,pc, and $L_J = 0.26$\,pc.}

\rev{Although $L_J = 0.13$\,pc and $0.26$\,pc mark reference levels along a continuous exponential trend (corresponding to $50\%$ and $100\%$ increases of $L_{J,\mathrm{ext}}$ relative to $L_J$) rather than sharp physical boundaries, their spatial layout clearly illustrates the nested inside-out transition across OMC-1. The $\lambda_{\min} = 0$ contours enclose the compact, fully compressive $(+,+,+)$ dense cores along the central ridge (Region~1). Immediately surrounding these cores, the $L_J = 0.13$\,pc and $L_J = 0.26$\,pc contours trace the intermediate ridge zone where extensive tides become increasingly comparable to local self-gravity (Region~2), beyond which the cloud transitions into the extended, strongly tide-regulated envelope ($L_J > 0.26$\,pc; Region~3).}

\bibliography{sample701}{}

\begin{thebibliography}{}
\expandafter\ifx\csname natexlab\endcsname\relax\def\natexlab#1{#1}\fi
\providecommand{\url}[1]{\href{#1}{#1}}
\providecommand{\dodoi}[1]{doi:~\href{http://doi.org/#1}{\nolinkurl{#1}}}
\providecommand{\doeprint}[1]{\href{http://ascl.net/#1}{\nolinkurl{http://ascl.net/#1}}}
\providecommand{\doarXiv}[1]{\href{https://arxiv.org/abs/#1}{\nolinkurl{https://arxiv.org/abs/#1}}}

\bibitem[{P. André {et~al.}(2014)André, Di~Francesco, Ward-Thompson, Inutsuka, Pudritz, \& Pineda}]{Andre2014}
André, P., Di~Francesco, J., Ward-Thompson, D., {et~al.} 2014, \bibinfo{title}{From Filamentary Networks to Dense Cores in Molecular Clouds: Toward a New Paradigm for Star Formation,} in Protostars and Planets VI, ed. H.~Beuther, R.~S. Klessen, C.~P. Dullemond, \& T.~Henning (University of Arizona Press), \dodoi{10.2458/azu_uapress_9780816531240-ch002}

\bibitem[{P. André {et~al.}(2010)André, Men'shchikov, Bontemps, Könyves, Motte, Schneider, Didelon, Minier, Saraceno, Ward-Thompson, Di~Francesco, White, Molinari, Testi, Abergel, Griffin, Henning, Royer, Merín, Vavrek, Attard, Arzoumanian, Wilson, Ade, Aussel, Baluteau, Benedettini, Bernard, Blommaert, Cambrésy, Cox, Di~Giorgio, Hargrave, Hennemann, Huang, Kirk, Krause, Launhardt, Leeks, Le~Pennec, Li, Martin, Maury, Olofsson, Omont, Peretto, Pezzuto, Prusti, Roussel, Russeil, Sauvage, Sibthorpe, Sicilia-Aguilar, Spinoglio, Waelkens, Woodcraft, \& Zavagno}]{Andre2010}
André, P., Men'shchikov, A., Bontemps, S., {et~al.} 2010, \bibinfo{title}{From filamentary clouds to prestellar cores to the stellar IMF: Initial highlights from the Herschel Gould Belt Survey,} A\&A, 518, L102, \dodoi{10.1051/0004-6361/201014666}

\bibitem[{D. Arzoumanian {et~al.}(2011)Arzoumanian, André, Didelon, Könyves, Schneider, Men’shchikov, Sousbie, Zavagno, Bontemps, Di~Francesco, Griffin, Hennemann, Hill, Kirk, Martin, Minier, Molinari, Motte, Peretto, Pezzuto, Spinoglio, Ward-Thompson, White, \& Wilson}]{Arzoumanian2011}
Arzoumanian, D., André, P., Didelon, P., {et~al.} 2011, \bibinfo{title}{Characterizing interstellar filaments with Herschel in IC 5146,} A\&A, 529, L6, \dodoi{10.1051/0004-6361/201116596}

\bibitem[{D. Arzoumanian {et~al.}(2019)Arzoumanian, André, Könyves, Palmeirim, Roy, Schneider, Benedettini, Didelon, Di~Francesco, Kirk, \& Ladjelate}]{Arzoumanian2019}
Arzoumanian, D., André, P., Könyves, V., {et~al.} 2019, \bibinfo{title}{Characterizing the properties of nearby molecular filaments observed with Herschel,} A\&A, 621, A42, \dodoi{10.1051/0004-6361/201832725}

\bibitem[{J. Bally(2008)Bally}]{Bally2008}
Bally, J. 2008, \bibinfo{title}{Overview of the Orion Complex,} in Handbook of Star Forming Regions, Volume I, ed. B.~Reipurth, Vol.~4, 459, \dodoi{10.48550/arXiv.0812.0046}

\bibitem[{E.~A. Bergin \& M. Tafalla(2007)Bergin \& Tafalla}]{Bergin2007}
Bergin, E.~A., \& Tafalla, M. 2007, \bibinfo{title}{Cold Dark Clouds: The Initial Conditions for Star Formation,} \araa, 45, 339–396, \dodoi{10.1146/annurev.astro.45.071206.100404}

\bibitem[{D. {Forgan} {et~al.}(2016){Forgan}, {Bonnell}, {Lucas}, \& {Rice}}]{Forgan2016}
{Forgan}, D., {Bonnell}, I., {Lucas}, W., \& {Rice}, K. 2016, \bibinfo{title}{{Tensor classification of structure in smoothed particle hydrodynamics density fields},} \mnras, 457, 2501, \dodoi{10.1093/mnras/stw103}

\bibitem[{R. Genzel \& J. Stutzki(1989)Genzel \& Stutzki}]{Genzel1989}
Genzel, R., \& Stutzki, J. 1989, \bibinfo{title}{The Orion molecular cloud and star-forming region,} \araa, 27, 41, \dodoi{10.1146/annurev.aa.27.090189.000353}

\bibitem[{A. Hacar {et~al.}(2018)Hacar, Tafalla, Forbrich, {et~al.}}]{Hacar2018}
Hacar, A., Tafalla, M., Forbrich, J., {et~al.} 2018, \bibinfo{title}{Fibers in the Orion Integral Filament,} \aap, 610, A77, \dodoi{10.1051/0004-6361/201731894}

\bibitem[{A. Hacar {et~al.}(2013)Hacar, Tafalla, Kauffmann, \& Kov{\'a}cs}]{Hacar2013}
Hacar, A., Tafalla, M., Kauffmann, J., \& Kov{\'a}cs, A. 2013, \bibinfo{title}{Cores, filaments, and bundles: hierarchical core formation in the L1495/B213 Taurus region,} \aap, 554, A55, \dodoi{10.1051/0004-6361/201220090}

\bibitem[{O. {Hahn} {et~al.}(2007){Hahn}, {Porciani}, {Carollo}, \& {Dekel}}]{Hahn2007}
{Hahn}, O., {Porciani}, C., {Carollo}, C.~M., \& {Dekel}, A. 2007, \bibinfo{title}{{Properties of dark matter haloes in clusters, filaments, sheets and voids},} \mnras, 375, 489, \dodoi{10.1111/j.1365-2966.2006.11318.x}

\bibitem[{C.~R. Harris {et~al.}(2020)Harris {et~al.}}]{harris2020array}
Harris, C.~R., {et~al.} 2020, \bibinfo{title}{{Array programming with NumPy},} Nature, 585, 357, \dodoi{10.1038/s41586-020-2649-2}

\bibitem[{J.~D. Hunter(2007)Hunter}]{Hunter2007}
Hunter, J.~D. 2007, \bibinfo{title}{{Matplotlib: A 2D graphics environment},} Computing in Science \& Engineering, 9, 90, \dodoi{10.1109/MCSE.2007.55}

\bibitem[{S.-i. {Inutsuka} \& S.~M. {Miyama}(1992){Inutsuka} \& {Miyama}}]{Inutsuka1992}
{Inutsuka}, S.-i., \& {Miyama}, S.~M. 1992, \bibinfo{title}{{A Criterion for Fragmentation of Interstellar Clouds},} \apj, 388, 392, \dodoi{10.1086/171161}

\bibitem[{J.~H. Jeans(1902)Jeans}]{Jeans1902}
Jeans, J.~H. 1902, \bibinfo{title}{I. The stability of a spherical nebula,} Philosophical Transactions of the Royal Society of London, Series A: Containing Papers of a Mathematical or Physical Character, 199, 1, \dodoi{10.1098/rsta.1902.0012}

\bibitem[{C.~J. Jog(2013)Jog}]{Jog2013}
Jog, C.~J. 2013, \bibinfo{title}{Jeans instability criterion modified by external tidal field,} \mnras, 434, L56, \dodoi{10.1093/mnrasl/slt077}

\bibitem[{ {Kainulainen, J.} {et~al.}(2017){Kainulainen, J.}, {Stutz, A. M.}, {Stanke, T.}, {Abreu-Vicente, J.}, {Beuther, H.}, {Henning, T.}, {Johnston, K. G.}, \& {Megeath, S. T.}}]{Kainulainen2017}
{Kainulainen, J.}, {Stutz, A. M.}, {Stanke, T.}, {et~al.} 2017, \bibinfo{title}{Resolving the fragmentation of high line-mass filaments with ALMA: the integral shaped filament in Orion A⋆,} A\&A, 600, A141, \dodoi{10.1051/0004-6361/201628481}

\bibitem[{ {Kumar, M. S. N.} {et~al.}(2020){Kumar, M. S. N.}, {Palmeirim, P.}, {Arzoumanian, D.}, \& {Inutsuka, S. I.}}]{Kumar2020}
{Kumar, M. S. N.}, {Palmeirim, P.}, {Arzoumanian, D.}, \& {Inutsuka, S. I.} 2020, \bibinfo{title}{Unifying low- and high-mass star formation through density-amplified hubs of filaments - The highest mass stars (>100 M⊙) form only in hubs★,} A\&A, 642, A87, \dodoi{10.1051/0004-6361/202038232}

\bibitem[{Y.-N. Lee \& P. Hennebelle(2018)Lee \& Hennebelle}]{Lee2018}
Lee, Y.-N., \& Hennebelle, P. 2018, \bibinfo{title}{Stellar mass spectrum within massive collapsing clumps: II. Thermodynamics and tidal forces of the first Larson core. A robust mechanism for the peak of the IMF,} A\&A, 611, A89, \dodoi{10.1051/0004-6361/201731523}

\bibitem[{G.-X. Li(2022)Li}]{Li2022}
Li, G.-X. 2022, \bibinfo{title}{Multiscale Decomposition of Astronomical Maps: A Constrained Diffusion Method,} \apjs, 259, 59, \dodoi{10.3847/1538-4365/ac4bc4}

\bibitem[{G.-X. Li(2024{\natexlab{a}})Li}]{li2024modificationjeanscriterionexternal}
Li, G.-X. 2024{\natexlab{a}}, \bibinfo{title}{Modification to the Jeans criterion by external tides: anisotropic fragmentation and formation of filaments,} \mnras, 532, 1126, \dodoi{10.1093/mnras/stae900}

\bibitem[{G.-X. Li(2024{\natexlab{b}})Li}]{li2023tidescloudscontrolstar}
Li, G.-X. 2024{\natexlab{b}}, \bibinfo{title}{Tides in clouds: control of star formation by long-range gravitational force,} \mnras, 528, L52, \dodoi{10.1093/mnrasl/slad149}

\bibitem[{G.-X. Li(2025{\natexlab{a}})Li}]{Li2025b}
Li, G.-X. 2025{\natexlab{a}}, Revealing hidden correlations from complex spatial distributions: Adjacent Correlation Analysis, \doarXiv{2506.05759}

\bibitem[{G.-X. Li(2025{\natexlab{b}})Li}]{li2025tidallycontrolledfragmentationblackholes}
Li, G.-X. 2025{\natexlab{b}}, Tidally-Controlled Fragmentation around Black Holes, Massive Clumps, Protostars, and the Galactic Center, \doarXiv{2509.18495}

\bibitem[{G.-X. Li \& M. Zhao(2025)Li \& Zhao}]{Li2025}
Li, G.-X., \& Zhao, M. 2025, Volume Density Mapper: 3D Density Reconstruction Algorithm for Molecular Clouds, \doarXiv{2509.17369}

\bibitem[{M.-M. Mac~Low \& R.~S. Klessen(2004)Mac~Low \& Klessen}]{MacLow2004}
Mac~Low, M.-M., \& Klessen, R.~S. 2004, \bibinfo{title}{Control of star formation by supersonic turbulence,} Reviews of Modern Physics, 76, 125, \dodoi{10.1103/RevModPhys.76.125}

\bibitem[{K.~M. Menten {et~al.}(2007)Menten, Reid, Forbrich, \& Brunthaler}]{Menten2007}
Menten, K.~M., Reid, M.~J., Forbrich, J., \& Brunthaler, A. 2007, \bibinfo{title}{The distance to the Orion Nebula,} A\&A, 474, 515, \dodoi{10.1051/0004-6361:20078247}

\bibitem[{S. Molinari {et~al.}(2010)Molinari, Swinyard, Bally, {et~al.}}]{Molinari2010}
Molinari, S., Swinyard, B., Bally, J., {et~al.} 2010, \bibinfo{title}{Clouds, filaments, and protostars: The Herschel Hi-GAL Milky Way,} A\&A, 518, L100, \dodoi{10.1051/0004-6361/201014659}

\bibitem[{P.~C. Myers(2009)Myers}]{Myers2009}
Myers, P.~C. 2009, \bibinfo{title}{Filamentary Structure of Star-forming Complexes,} \apj, 700, 1609, \dodoi{10.1088/0004-637X/700/2/1609}

\bibitem[{J. {Ostriker}(1964){Ostriker}}]{Ostriker1964}
{Ostriker}, J. 1964, \bibinfo{title}{{The Equilibrium of Polytropic and Isothermal Cylinders},} \apj, 140, 1056, \dodoi{10.1086/148005}

\bibitem[{A. Roy {et~al.}(2013)Roy, Martin, Polychroni, Bontemps, Abergel, André, Arzoumanian, Di~Francesco, Hill, Konyves, Nguyen-Luong, Pezzuto, Schneider, Testi, \& White}]{Roy2013}
Roy, A., Martin, P.~G., Polychroni, D., {et~al.} 2013, \bibinfo{title}{CHANGES OF DUST OPACITY WITH DENSITY IN THE ORION A MOLECULAR CLOUD,} \apj, 763, 55, \dodoi{10.1088/0004-637x/763/1/55}

\bibitem[{A. Sato {et~al.}(2023)Sato, Takahashi, Ishii, Ho, Machida, Carpenter, A.~Zapata, Teixeira, \& Suri}]{Sato2023}
Sato, A., Takahashi, S., Ishii, S., {et~al.} 2023, \bibinfo{title}{ALMA Fragmented Source Catalog in Orion (FraSCO). I. Outflow Interaction within an Embedded Cluster in OMC-2/FIR 3, FIR 4, and FIR 5,} \apj, 944, 92, \dodoi{10.3847/1538-4357/aca7c9}

\bibitem[{S. Schneider \& B.~G. Elmegreen(1979)Schneider \& Elmegreen}]{Schneider1979}
Schneider, S., \& Elmegreen, B.~G. 1979, \bibinfo{title}{Random sampling of a filamentary structure - Detailed models for the orientation of galaxies in the Local Supercluster and the Davidsen-Hartwick-Pye effect,} \apjs, 41, 87, \dodoi{10.1086/190609}

\bibitem[{J.~D. {Soler} {et~al.}(2013){Soler}, {Hennebelle}, {Martin}, {Miville-Desch{\^e}nes}, {Netterfield}, \& {Fissel}}]{soler}
{Soler}, J.~D., {Hennebelle}, P., {Martin}, P.~G., {et~al.} 2013, \bibinfo{title}{{An Imprint of Molecular Cloud Magnetization in the Morphology of the Dust Polarized Emission},} \apj, 774, 128, \dodoi{10.1088/0004-637X/774/2/128}

\bibitem[{H. Takemura {et~al.}(2023)Takemura, Nakamura, Arce, Schneider, Ossenkopf-Okada, Kong, Ishii, Dobashi, Shimoikura, Sanhueza, Tsukagoshi, Padoan, Klessen, Goldsmith, Burkhart, Lis, Sánchez-Monge, Shimajiri, \& Kawabe}]{Takemura2023}
Takemura, H., Nakamura, F., Arce, H.~G., {et~al.} 2023, \bibinfo{title}{CARMA-NRO Orion Survey: Unbiased Survey of Dense Cores and Core Mass Functions in Orion A,} \apjs, 264, 35, \dodoi{10.3847/1538-4365/aca4d4}

\bibitem[{M.~T. Valdivia-Mena {et~al.}(2022)Valdivia-Mena, Pineda, Segura-Cox, Caselli, Neri, López-Sepulcre, Cunningham, Bouscasse, Semenov, Henning, Piétu, Chapillon, Dutrey, Fuente, Guilloteau, Hsieh, Jiménez-Serra, Marino, Maureira, Smirnov-Pinchukov, Tafalla, \& Zhao}]{Valdivia_Mena_2022}
Valdivia-Mena, M.~T., Pineda, J.~E., Segura-Cox, D.~M., {et~al.} 2022, \bibinfo{title}{PRODIGE – envelope to disk with NOEMA: I. A 3000 au streamer feeding a Class I protostar,} A\&A, 667, A12, \dodoi{10.1051/0004-6361/202243310}

\bibitem[{P. Virtanen {et~al.}(2020)Virtanen, Gommers, Oliphant, {et~al.}}]{Virtanen2020}
Virtanen, P., Gommers, R., Oliphant, T.~E., {et~al.} 2020, \bibinfo{title}{{SciPy} 1.0: fundamental algorithms for scientific computing in {Python},} Nature Methods, 17, 261, \dodoi{10.1038/s41592-019-0686-2}

\bibitem[{R. Zavala-Molina {et~al.}(2023)Zavala-Molina, Ballesteros-Paredes, Gazol, \& Palau}]{Zavala2023}
Zavala-Molina, R., Ballesteros-Paredes, J., Gazol, A., \& Palau, A. 2023, \bibinfo{title}{The effect of tidal forces on the Jeans instability criterion in star-forming regions,} \mnras, 524, 4614–4630, \dodoi{10.1093/mnras/stad2091}

\bibitem[{M. {Zhao} {et~al.}(2026){Zhao}, {Li}, {Xu}, \& {Qiu}}]{Zhao2026}
{Zhao}, M., {Li}, G.-X., {Xu}, D., \& {Qiu}, K. 2026, \bibinfo{title}{{Equation versus AI: Predicting Density and Measuring Width of Molecular Clouds by Multiscale Decomposition},} \apj, 997, 345, \dodoi{10.3847/1538-4357/ae3377}

\end{thebibliography}
\bibliographystyle{aasjournalv7}

\end{document}